%% file: main.tex
\documentclass[letterpaper,twocolumn,10pt]{article}
\usepackage{usenix-2020-09}
\usepackage{booktabs,xspace,url,graphicx,tabularx}
\microtypesetup{expansion=false}
\usepackage{tikz}
\usepackage{enumitem}
\usepackage{flafter}
\usepackage{colortbl}
\definecolor{hmup}{HTML}{2CA25F}
\definecolor{hmdn}{HTML}{B3261E}
\makeatletter
\let\heat@cellcolor\cellcolor
\def\heat@split#1!#2!#3\relax{\def\heat@base{#1}\def\heat@pct{#2}}
\def\heat@dn{hmdn}
\renewcommand{\cellcolor}[1]{\heat@cellcolor{#1}\heat@split#1!0!\relax\ifx\heat@base\heat@dn\ifnum\heat@pct>69 \color{white}\fi\fi}
\makeatother
\DeclareMathSizes{8}{8}{8}{8}
\DeclareMathSizes{9}{9}{8}{8}
\DeclareMathSizes{10}{10}{8}{8}
\DeclareMathSizes{12}{12}{8}{8}
\DeclareMathSizes{14.4}{14.4}{10}{8}

\newcommand{\Pfollow}{Follow}
\newcommand{\Prenew}{Renew}
\newcommand{\Precheck}{Revisit}
\DeclareRobustCommand{\offaxis}{\tikz\fill (0,0) -- (1.1ex,0.55ex) -- (1.1ex,-0.55ex) -- cycle;}

\newcommand{\sys}{autonuma\_ext\xspace}
\newcommand{\sysnote}{}
\newcommand{\papertitle}{autonuma\_ext: Memory Protection Keys as an Immediate Signal\\for Extensible NUMA Balancing}

\pdfinfoomitdate=1 \pdfsuppressptexinfo=-1 \pdftrailerid{}

\makeatletter
\renewcommand\paragraph{\@startsection{paragraph}{4}{\z@}{1.6ex plus .4ex minus .2ex}{-1em}{\normalfont\normalsize\bfseries}}
\makeatother
\newcommand{\cbsep}{1pt}

\title{\Large\bf \papertitle}
\author{}
\date{}

\makeatletter
\def\@maketitle{\newpage
 \vbox to 1.5in{
 \vspace*{\fill}
 \vskip 2em
 \begin{center}%
  {\Large\bf \@title \par}%
  \vskip 1.1em
  {\large Jean-Pierre Lozi, Yu Liang, and Julia Lawall \par}%
  \vskip 0.35em
  {\large\it Inria, Paris, France \par}%
 \end{center}%
 \par
 \vspace*{\fill}
 }
}
\makeatother

\begin{document}
\maketitle

\input{sections/00-abstract}
\input{sections/01-introduction}
\input{sections/02-background}
\input{sections/03-key-faults-as-a-placement-signal}
\input{sections/04-policy-interface}
\input{sections/05-policies}
\input{sections/06-implementation}
\input{sections/07-evaluation}
\input{sections/08-discussion}
\input{sections/09-related-work}
\input{sections/10-conclusion}
\bibliographystyle{abbrv}
\bibliography{refs}

\end{document}

%% file: sections/00-abstract.tex
\begin{abstract}
On NUMA machines, a thread runs faster when its memory is on its own node.
The Linux NUMA balancer thus periodically searches for misplaced pages, by
scanning the memory of each process. The scan makes pages inaccessible, so
that the next access to each page faults.  The kernel then migrates a page
when its faults come from another node. Faults on scanned pages slow the
program down, and occur on both local and remote accesses. The kernel
therefore limits the number of pages scanned at a given time, and thus it
can take tens of seconds to notice a misplaced page.

We show that misplaced pages can be detected using memory protection keys,
eliminating the scan and making only remote accesses fault. Our kernel tags
memory with a key for the node on which the memory is located, such that
each thread may only access memory that has the key of its own node. Local
accesses then never fault, and a remote access is detected at once. We
present \sys, an extensible NUMA balancer in which eBPF policies decide
how to handle each fault. On two machines, each with four NUMA nodes,
a policy that migrates memory to the node that accesses it, and later rechecks its decisions, runs 16 parallel programs 1.21$\times$ and 1.38$\times$ faster than NUMA balancing when
threads stay on their CPUs, and 1.27$\times$ and 1.32$\times$ faster after
we move the threads to another node. On three machines, each with two
nodes, a replication policy runs five read-mostly programs 1.29$\times$ to
1.51$\times$ faster than when using NUMA balancing.
\end{abstract}

%% file: sections/01-introduction.tex
\section{Introduction}
\label{sec:intro}

\begin{figure}[t]
\centering
\includegraphics{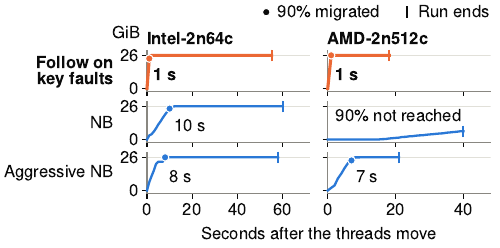}
\caption{Memory migrated after the threads of the NAS benchmark MG (class D) move to the other NUMA node, on two machines. Top row: our approach (\S\ref{sec:mechanism}). A machine's name gives its vendor, NUMA nodes (n), and CPUs (c).}
\label{fig:timeline}
\end{figure}

On a multi-socket machine, memory is divided into \emph{NUMA nodes}. Each
node groups a set of cores with the memory that is closest to them, usually
one node per processor socket. A thread accesses the memory of its own node
faster than that of another node, so the kernel should keep the data that a
thread uses on the node where the thread runs. By default, Linux allocates
a page on the node of the thread that first touches it. This
\emph{first-touch} policy misplaces memory in two situations. First, a
single thread of a program may initialize the data that all its threads
then use: four of the seven applications that we evaluate allocate at least 98\% of their memory on a single node in this way
(\S\ref{sec:eval-main}). Second, threads may move after they have touched
their data, if the scheduler migrates them to balance load. Operators also
pack containers on as few NUMA nodes as their performance objectives
allow~\cite{funston-containers}, and a running container may move to the
CPUs\footnote{We use the term CPU for a hardware thread, as Linux does.} of
other nodes when other containers arrive or leave.

Linux corrects such placements with \emph{NUMA balancing}
(NB)~\cite{numa-balancing}, enabled by default on machines with multiple
NUMA nodes. A balancer should react quickly, since a program runs more
slowly when its memory is misplaced. NB, however, reacts
slowly. Figure~\ref{fig:timeline} studies MG, a NAS benchmark~\cite{npb}
that uses 26\,GiB of memory (class D). We move each thread to the opposite
node of a two-node machine, leaving the thread's memory on the wrong node,
and plot the memory that is then migrated. On the machine Intel-2n64c, NB
needs 10\,s to migrate 90\% of this memory. On AMD-2n512c NB has migrated
only a quarter when the run ends. With our approach (top row), 1\,s
suffices on both machines.

NB is slow because of how it observes memory accesses. It periodically
scans the address space of a process: it makes a range of pages
inaccessible, so that the next access to each of these pages takes a page
fault, called a \emph{hinting fault}. The fault tells the kernel which
thread, and thus which node, accesses the page; NB migrates a page whose
hinting faults come from another node. Hinting faults are the \emph{signal}
from which NB learns where memory is used, and this signal is expensive. A
hinting fault is taken whether the access is local or remote, so the kernel
pays for every access that it observes, including accesses to memory that
is already well placed. NB therefore limits how much memory it scans per
second: at its default settings, one pass over a 26\,GiB process takes 10 to 60\,s (\S\ref{sec:background}).  Scanning faster does not solve the problem. An \emph{aggressive}
configuration of NB scans sooner, and scans more memory at a time. In
Figure~\ref{fig:timeline}, it still needs 8 and 7\,s to migrate 90\% of the
memory of MG, and it causes more hinting faults on every page, whether the
page is misplaced or not. Research systems such as Carrefour instead rely
on hardware sampling~\cite{carrefour,carrefour-lp,asymsched}, in which the
processor reports one memory access out of many. Sampling therefore misses
most accesses: after threads move, 
at least half of our programs are slower with Carrefour than with NB, by up to 3.13$\times$ (\S\ref{sec:eval-carrefour}).

What NB lacks is a signal that only remote accesses produce. Our observation is that existing hardware can
provide one. Recent Intel and AMD processors associate a \emph{protection key} with every
page~\cite{linux-pkeys}. A per-thread register, the PKRU, enables or disables each key, and a thread faults when it accesses a page whose key is disabled. Our idea is to give the memory of each NUMA node its
own key, and to set the PKRU of each thread so that it enables only the key of the node on
which the thread runs. A thread accesses the memory of its own node at full speed, and its
first access to memory of another node takes a fault, which we call a \emph{key fault}
(\S\ref{sec:mechanism}). An application that uses protection keys itself can still use our approach, which leaves it at least one key (\S\ref{sec:discussion}).

Using key faults, we built \sys{}\sysnote, an extensible NUMA balancer for Linux. Our kernel manages protection keys, handles key faults, and migrates pages. At each key fault, it calls a \emph{policy}, an eBPF program that makes the placement decisions, in the way that sched\_ext~\cite{sched-ext} calls an eBPF scheduler. The top row of Figure~\ref{fig:timeline} is obtained with \emph{\Pfollow}, a minimal policy that migrates memory once, to the node that accesses it. \Pfollow{} is a building block, not a policy meant for general use. No single policy suits every workload, so we wrote four others (\S\ref{sec:policies}). Two are general-purpose and extend \Pfollow: \emph{\Prenew} lets memory migrate again later, and \emph{\Precheck} also looks again, from time to time, at the memory that several nodes share. A third applies the rules of Carrefour (\emph{Carrefour's rules}), \looseness=-1 and a specialized policy replicates read-mostly data.

\begin{table}[t]
\centering\footnotesize
\setlength{\tabcolsep}{4.5pt}
\newcolumntype{N}{wc{0.66cm}}
\begin{tabularx}{\columnwidth}{@{}XNNNNNN}
\toprule
 & \multicolumn{2}{c}{Conv} & \multicolumn{2}{c}{CloverLeaf} & \multicolumn{2}{c}{CloverLeaf} \\
 & \multicolumn{2}{c}{in place} & \multicolumn{2}{c}{in place} & \multicolumn{2}{c}{moved} \\
\cmidrule(lr){2-3}\cmidrule(lr){4-5}\cmidrule(l){6-7}
Setting & 128c & 144c & 128c & 144c & 128c & 144c \\
\midrule
No balancing & 133 & 945 & 27.9 & 29.1 & 92.2 & 94.2 \\
Interleave & \cellcolor{hmup!64}77.5 & \cellcolor{hmup!70}138 & \cellcolor{hmdn!85}56.9 & \cellcolor{hmdn!85}53.4 & \cellcolor{hmup!29}57.0 & \cellcolor{hmup!34}52.8 \\
NB & \cellcolor{hmup!10}126 & \cellcolor{hmup!10}733 & 27.9 & 29.1 & \cellcolor{hmup!50}39.8 & \cellcolor{hmup!49}41.4 \\
Aggressive NB & \cellcolor{hmup!14}118 & \cellcolor{hmup!17}588 & 28.0 & 29.3 & \cellcolor{hmup!37}49.3 & \cellcolor{hmup!23}64.4 \\
\midrule
Carrefour's rules & \cellcolor{hmup!42}93.2 & \cellcolor{hmup!63}169 & 28.0 & 29.3 & \cellcolor{hmup!63}31.9 & \cellcolor{hmup!62}33.2 \\
\Prenew{} & \cellcolor{hmup!70}73.4 & \cellcolor{hmup!70}139 & 27.9 & 29.0 & \cellcolor{hmup!70}28.5 & \cellcolor{hmup!70}29.3 \\
\Precheck{} & \cellcolor{hmup!70}73.4 & \cellcolor{hmup!70}139 & 27.9 & 28.7 & \cellcolor{hmup!70}28.5 & \cellcolor{hmup!70}29.1 \\
\bottomrule
\end{tabularx}
\caption{Run times in seconds on Intel-4n128c and Intel-4n144c (columns 128c and 144c). A cell is green when its setting is faster than no balancing, and red when it is slower. The darkest green is the fastest setting of the column.}
\label{tab:opening}
\end{table}

Table~\ref{tab:opening} gives the run times of two applications on two four-node machines, Intel-4n128c and Intel-4n144c. Each application runs one thread per CPU. Conv, the convolution layers of ResNet-50 in the oneDNN library, allocates its
memory on a single node, although its threads run on all four nodes. On Intel-4n144c, it takes 945\,s with no balancing, against
138\,s when its pages are \emph{interleaved} across the
nodes. CloverLeaf~\cite{cloverleaf}, a hydrodynamics application, is the opposite case: first touch places it well. With its threads in place, it takes 29.1\,s, against 53.4\,s with interleaving. No static placement thus suits both applications. When we migrate the threads of CloverLeaf to the next node during the run, it takes 94.2\,s with no balancing. NB is too slow for both applications: Conv takes 733\,s, and CloverLeaf takes 41.4\,s after its move. Under aggressive NB, they take 588 and 64.4\,s. Without any tuning, \Prenew{} and \Precheck{} make Conv as fast as with interleaving, and CloverLeaf as fast after its move as in place.

This paper makes the following contributions.
\begin{itemize}[leftmargin=1.1em,itemsep=0pt,parsep=0pt,topsep=2pt,partopsep=0pt]
\item We explain why NB is slow: local and remote accesses fault alike, so it must scan slowly, and a faster scan helps little after threads move (\S\ref{sec:background}, \S\ref{sec:eval-signal}).
\item We show how memory protection keys provide a placement signal that only remote accesses
pay for (\S\ref{sec:mechanism}).
\item We design \sys, an extensible NUMA balancer in which eBPF policies make placement
decisions from key faults (\S\ref{sec:interface}), and four policies: \Prenew, \Precheck, Carrefour's rules~\cite{carrefour}, and a replication policy (\S\ref{sec:policies}).
\item We evaluate \sys on five machines (\S\ref{sec:eval}). On the two four-node machines, \Precheck{} runs 16 parallel programs 1.21$\times$ and 1.38$\times$ faster than NB when threads stay in place, and 1.27$\times$ and 1.32$\times$ faster after threads move. Key faults account for most of these gains, and after threads move, Carrefour's rules run programs faster on key faults than Carrefour on hardware samples. Replication runs five read-mostly programs 1.29$\times$ to
1.51$\times$ faster than NB. We also measure what each policy costs.
\end{itemize}

Section~\ref{sec:background} gives background. Section~\ref{sec:mechanism} presents key faults, Section~\ref{sec:interface} the interface, Section~\ref{sec:policies} the policies, and Section~\ref{sec:impl} the implementation. Section~\ref{sec:eval} evaluates \sys, Section~\ref{sec:discussion} discusses its limitations, and Section~\ref{sec:related} covers related work. Finally, Section~\ref{sec:conclusion} concludes.

%% file: sections/02-background.tex
\section{Background}
\label{sec:background}

We first describe how NB observes memory accesses and why its scan is slow. We then present protection keys.

\paragraph{NUMA balancing.}
NB observes the memory accesses of a process through a periodic scan of its address space. Once per \emph{scan period}, after a scheduler tick, one of the threads of the process makes a range of the address space inaccessible as it returns to user space. This range starts where the previous one ended, at a position that all threads share, and its length is the \emph{scan size}.
 The next access to
each page of the range takes a hinting fault, in which the kernel compares the NUMA node of the
faulting thread with the node that holds the page. NB migrates the page to the node of the
faulting thread when two consecutive hinting faults on this page come from that node, so a
misplaced page usually migrates at its second hinting fault. NB also uses hinting faults to place threads: it groups the threads that share memory, and asks the scheduler to prefer, for each group, the node with the most hinting faults of the group.

\paragraph{Scan rate.}
Since every hinting fault has a cost, NB limits how much memory it scans per second. At the default settings, the scan of a process starts 1\,s after the process does, and the scan size is 256\,MiB.
 The kernel adapts the scan period of each thread: it lengthens
the period when most of the hinting faults were local or on pages that a single thread uses,
and shortens it otherwise, within two bounds. At this scan size, the scan covers at most 2.5\,GiB per second, and one pass over the address space takes at most 60\,s. One pass over a 26\,GiB
process thus takes 10 to 60\,s. Moreover, for threads that share memory, the kernel lengthens
the scan period in proportion to the number of these threads. This lengthening also applies to the shorter period that NB sets when the scheduler migrates a thread to another NUMA node. After the 512 threads of MG move to the other node on AMD-2n512c, we measure a scan
period of 1.0\,s. A faster scan finds misplaced pages sooner but adds hinting faults on all other pages. Since 2021, the scan settings have been files of the debug file system, as knobs that ``really are debug only''~\cite{sched-debugfs}. We therefore expect deployments to run NB at its defaults, our baseline.

\paragraph{Memory protection keys.}
Intel processors since Skylake-SP and AMD processors since Zen~3 support memory protection
keys. Each page-table entry carries a 4-bit key, and a
per-thread register, the PKRU (protection key rights for user
pages), holds an access-disable bit and a write-disable bit for
each of the 16 keys. A data access to a page whose key is disabled in the PKRU of the accessing thread faults. Changing the key of a page requires a page-table update, whereas enabling or disabling a key for a thread is an inexpensive, unprivileged write to its PKRU. Arm introduced a similar feature, permission overlays, with eight keys, in Armv8.9~\cite{arm-features,linux-pkeys}. Protection keys were designed to isolate parts of an address space~\cite{erim,hodor,libmpk,cubicleos,epk,flexos,colorguard}. By default, all pages carry key~0, the \emph{default key}, which every thread has enabled. An application obtains another key with \texttt{pkey\_alloc}~\cite{linux-pkeys}.

%% file: sections/03-key-faults-as-a-placement-signal.tex
\section{Key Faults as a Placement Signal}
\label{sec:mechanism}

Section~\ref{sec:background} showed that NB must make local and remote accesses fault alike to observe placement, which forces a trade-off between the overhead of its scan and its reaction time. \sys avoids this trade-off: it uses protection keys so that only remote accesses fault. This section explains how, and what these key faults tell a placement policy (\S\ref{sec:interface}).

\sys tracks the private anonymous memory of the processes that opt in to it
(\S\ref{sec:impl}), in \emph{units}. A unit is a 2\,MiB huge page or, where memory is mapped
with 4\,KiB pages, a fixed-size range of such pages (256\,KiB in our experiments). The
\emph{home node} of a unit is the NUMA node on which its memory is currently allocated. \sys
assigns to every unit a protection key that encodes a set of nodes, the \emph{allowed set} of
the unit: threads that run on a node of this set access the unit without faulting. Initially,
the allowed set of a unit contains only its home node. Our kernel sets the PKRU of each thread so that a key is enabled if its set contains the node on which the thread runs. For example, a unit whose allowed set is $\{1,2\}$ carries the key of $\{1,2\}$, which only the threads on nodes 1 and~2 have enabled. Our kernel loads the PKRU at every context switch, so the PKRU remains correct when the scheduler migrates a thread to another node. A thread thus accesses the units of its own node without any fault, and its first access to a unit of another node takes a key fault.
 Since all the pages of a unit carry the same key, there is one key fault per unit rather
than one per page.

A key encodes a set of NUMA nodes because several nodes may share a unit, in which case none of them should keep faulting on it. A machine with four NUMA nodes has 15 non-empty sets of nodes, and a process has 16 keys. This encoding therefore supports machines with up to four nodes; larger machines need a different encoding (\S\ref{sec:discussion}). We say that a unit is \emph{open} when its allowed set contains every node: it then carries the default key, and no access to it faults.

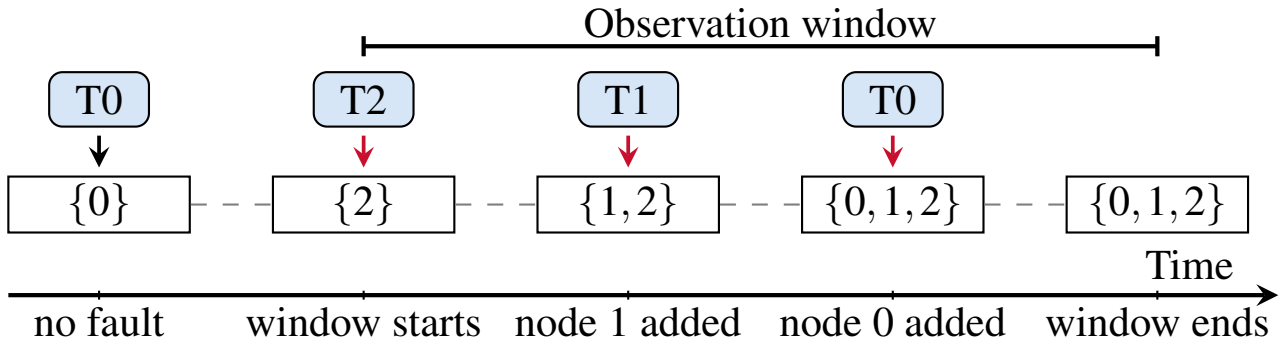
\begin{figure}[t]
\centering
\newcommand{\figT}[1]{T#1}
\definecolor{kfred}{HTML}{C8102E}
\definecolor{thrblue}{HTML}{D6E6F7}
\begin{tikzpicture}[
  font=\footnotesize, >=stealth, x=1cm, y=0.37cm,
  unit/.style={draw, minimum width=1.2cm, minimum height=0.37cm, inner sep=1pt, fill=white},
  thr/.style={draw, rounded corners=2.5pt, inner sep=1pt, minimum width=0.66cm, minimum height=0.36cm, fill=thrblue},
  lbl/.style={text=black, align=center, inner sep=1pt},
  acc/.style={->, line width=0.7pt, shorten <=1.5pt, shorten >=1.5pt}]
\draw[->, thick] (0, 0) -- (8.4, 0) node[above left, inner sep=1pt, xshift=-7pt, yshift=1.5pt] {Time};
\foreach \x in {0.6, 2.35, 4.1, 5.85, 7.6} { \draw (\x, 0.08) -- (\x, -0.08); }
\node[unit] (u1) at (0.6, 1.62) {$\{0\}$};
\node[unit] (u2) at (2.35, 1.62) {$\{2\}$};
\node[unit] (u3) at (4.1, 1.62) {$\{1,2\}$};
\node[unit] (u4) at (5.85, 1.62) {$\{0,1,2\}$};
\node[unit] (u5) at (7.6, 1.62) {$\{0,1,2\}$};
\draw[dashed, gray] (u1) -- (u2) -- (u3) -- (u4) -- (u5);
\node[thr] (t0a) at (0.6, 3.5) {\figT{0}};
\node[thr] (t2) at (2.35, 3.5) {\figT{2}};
\node[thr] (t1) at (4.1, 3.5) {\figT{1}};
\node[thr] (t0b) at (5.85, 3.5) {\figT{0}};
\draw[acc] (t0a) -- (u1);
\draw[acc, kfred] (t2) -- (u2);
\draw[acc, kfred] (t1) -- (u3);
\draw[acc, kfred] (t0b) -- (u4);
\node[lbl, below] at (0.6, -0.1) {no fault};
\node[lbl, below] at (2.35, -0.1) {window starts};
\node[lbl, below] at (4.1, -0.1) {node 1 added};
\node[lbl, below] at (5.85, -0.1) {node 0 added};
\node[lbl, below] at (7.6, -0.1) {window ends};
\draw[thick] (2.35, 4.45) -- (7.6, 4.45);
\draw[thick] (2.35, 4.27) -- (2.35, 4.63);
\draw[thick] (7.6, 4.27) -- (7.6, 4.63);
\node[above, inner sep=1.5pt] at (4.975, 4.45) {Observation window};
\end{tikzpicture}
\caption{An observation window on a unit whose home node is node 0. T0, T1, and T2 are threads that run on nodes 0, 1, and 2. Each rectangle gives the allowed set of the unit at that time,
and a red arrow is an access that takes a key fault.}
\label{fig:mechanism}
\end{figure}

A key fault reveals one NUMA node that accesses a unit. A policy often needs to know all of them, and in particular whether the home node itself still accesses the unit. Since the threads of the home node never fault on the unit, our kernel
must temporarily remove the home node from the allowed set to find out. This is the purpose of
an \emph{observation window}, which a policy can request at a key fault.
Figure~\ref{fig:mechanism} illustrates an observation window on a unit whose home node is
node~0. Initially, the allowed set of the unit is $\{0\}$, and the accesses of thread T0, which
runs on node 0, do not fault. When thread T2, which runs on node 2, accesses the unit, it takes
a key fault. Our kernel then starts an observation window by changing the allowed set to
$\{2\}$: T2 can retry its access, and every other node, including the home node, now faults at
its next access to the unit. Each of these faults adds the faulting node to the allowed set, as
T1 and then T0 do in Figure~\ref{fig:mechanism}, so each node faults at most once during the
window. Windows end at the boundaries of 100\,ms periods: a window ends at the second boundary after its start, 100 to 200\,ms later. A policy that needs a longer observation can combine the sets of several windows, as Carrefour's rules do over one second (\S\ref{sec:policies-other}). When a window ends, our kernel passes to the policy the set of nodes that have accessed the unit, $\{0,1,2\}$ in the figure. The policy can then open the unit, which leaves it on its home node. It can also ask to migrate the unit to a node of its choice. Our kernel then makes the unit inaccessible, and the next thread that accesses it migrates it. If this thread runs on the home node, our policies keep the unit there.

CPUs cache the key of a page in their TLBs. Changing the allowed set of a unit could thus require interrupting CPUs to flush their stale entries, but it rarely does. When a NUMA node is added to an allowed set, a stale TLB entry causes at
worst one spurious key fault, so our kernel only flushes the TLB of the faulting CPU. When a
node is removed, as at the start of an observation window, its CPUs may still access the unit through stale entries. Our kernel batches the corresponding flushes, as earlier work did to reduce TLB shootdowns~\cite{amit-tlb,amit-shootdowns}: it performs them at the boundaries of the 100\,ms periods, when it ends the windows that are due.

\looseness=-1 \sys coexists with applications that use protection keys themselves. When a process opts in, \sys reserves the keys that it needs in the key allocator of the process, so \texttt{pkey\_alloc} never returns them to the application. On a machine with two NUMA nodes, \sys needs two of the 15 keys that a process can allocate, one per node, since the set of both nodes uses the default key. Our kernel only modifies the PKRU bits of its own keys. If an application writes the PKRU without preserving the bits of our keys, a thread may take a spurious fault or miss a key fault, until our kernel restores the bits at its next key fault or context switch. 

%% file: sections/04-policy-interface.tex
\section{Policy Interface}
\label{sec:interface}

A key fault tells our kernel which NUMA node accesses a unit, but not where the unit should be. No single placement policy suits every workload. A latency-sensitive service may prefer a policy that causes as few faults as possible, and read-mostly memory that every NUMA node accesses is better replicated than migrated. \sys therefore separates mechanism from policy, as
sched\_ext~\cite{sched-ext} does for scheduling. Our kernel implements the mechanisms: it
manages keys and PKRU values, handles key faults, runs observation windows, flushes TLBs, and migrates pages. A policy makes the placement decisions. It is an eBPF program that registers a set of callbacks through \texttt{struct\_ops}.

\begin{table}[b]
\centering\footnotesize
\setlength{\tabcolsep}{3pt}
\begin{tabularx}{\columnwidth}{@{}l>{\raggedright\arraybackslash}X>{\raggedright\arraybackslash}X@{}}
\toprule
\raisebox{-0.5\normalbaselineskip}[0pt][0pt]{Callback} & \raisebox{-0.5\normalbaselineskip}[0pt][0pt]{Invoked} & Its return value asks our kernel to \\
\midrule
\texttt{key\_fault} & At a key fault on a unit & Migrate the unit to the faulting node, start an observation window, add the node to the allowed set, or open the unit \\
\addlinespace[\cbsep]
\texttt{unit\_due} & After an observation window & Migrate the unit to a node, or open it, optionally with a replication or a later recheck \\
\addlinespace[\cbsep]
\texttt{node\_left} & When the process can no longer run on a node & Recheck the open units of the process, or do nothing \\
\bottomrule
\end{tabularx}
\caption{The main callbacks of a \sys policy for key faults, with their main requests.}
\label{tab:callbacks}
\end{table}

Table~\ref{tab:callbacks} lists the main callbacks for key faults. Our kernel invokes a callback
when the corresponding event occurs, and it then acts according to the value that the callback
returns. A callback can run arbitrary eBPF code to compute this value, and it can keep state
across invocations in eBPF maps. It affects the placement of memory only through its return value: the
right column of the table lists the main requests that each callback can make. A fourth callback, \texttt{replica}, informs the policy when our kernel has created, refused, or removed replicas of a unit (\S\ref{sec:policies-copy}). Other callbacks are invoked where NB makes its own decisions: at each hinting fault of its scan (\texttt{hint\_fault}), when it sets its scan rate, and when it places threads. With them, a policy can
be driven by the scan of NB (\S\ref{sec:eval-signal}), and NB itself can be written as a
policy (\S\ref{sec:eval-cost}).

Each callback receives the information that our kernel has about the event.
\texttt{key\_fault} receives the home node of the unit, its allowed set, the time of its last
migration, and the node of the faulting thread. It also receives the node on which this thread
ran before the scheduler last migrated it, and the time of that migration. Our kernel records both at context switches. \texttt{unit\_due} receives the set of nodes that have accessed the unit during the observation window.  When it opens a unit, a policy can ask for its replication (\S\ref{sec:policies-copy}). It can also ask for a \emph{recheck} of the unit after a delay. Its return value encodes this delay as a power of two of 100\,ms periods (\S\ref{sec:mechanism}), up to $2^9$ periods (51.2\,s), since our kernel schedules rechecks in a table that spans 1,024 periods. Our kernel then reduces the allowed set of the unit to its home node again, so that the next access from another node takes a key fault. A policy can also store 64 bits of state for each unit.

A policy is not trusted by our kernel. The eBPF verifier guarantees that each callback terminates, cannot sleep, and writes only to its maps and to the 64 bits that the policy stores for a unit. Our kernel validates every return value. A key fault cannot remain unanswered, since the faulting thread cannot proceed until its NUMA node is in the allowed set of the unit. When a callback
returns an invalid value, or when no policy is loaded, our kernel therefore applies the rules of \Pfollow{} (\S\ref{sec:policies-default}) itself. A faulty policy can thus degrade
performance, by placing memory poorly or migrating it too often, but it cannot corrupt kernel state or block a thread indefinitely.

The callbacks of Table~\ref{tab:callbacks} execute in the threads of the application. Several threads can fault on the same unit at once, but only one invokes \texttt{key\_fault}, and it holds a lock on the unit until the decision is recorded. A process has 1,024 such locks, which its units share. A thread that faults on a unit whose lock is taken, or that another thread is migrating, returns to user space and retries its access. A key fault thus only delays the threads that fault at the same time on the same unit, or on a unit that shares its lock.
When observation windows are due to end, the next thread of the process that returns to user
space after a scheduler tick invokes \texttt{unit\_due}, which is also how NB executes its
scan.

%% file: sections/05-policies.tex
\section{Policies}
\label{sec:policies}

We wrote four policies. \Prenew{} and \Precheck{} are general-purpose and share a building block, \Pfollow{} (\S\ref{sec:policies-default}). A third applies the rules of Carrefour~\cite{carrefour} (\S\ref{sec:policies-other}), and a fourth is specialized: it replicates read-mostly memory (\S\ref{sec:policies-copy}).

\subsection{General-Purpose Policies}
\label{sec:policies-default}

\Pfollow{} is the building block of \Prenew{} and \Precheck, not a policy meant for general use. \Prenew{} extends \Pfollow, and \Precheck{} extends \Prenew. Table~\ref{tab:policies} gives what each does and the limitation that it addresses.

\begin{table}[t]
\centering\footnotesize
\setlength{\tabcolsep}{3pt}
\begin{tabularx}{\columnwidth}{@{}l>{\raggedright\arraybackslash}X>{\raggedright\arraybackslash}X@{}}
\toprule
Policy & What it does & Limitation that it addresses \\
\midrule
\Pfollow{} & Migrates a unit to the NUMA node that accesses it & Memory stays where first touch allocated it \\
\addlinespace[\cbsep]
\Prenew{} & Also lets a unit migrate again, at most once per second & \Pfollow's decisions are final (with one exception) \\
\addlinespace[\cbsep]
\Precheck{} & Also rechecks the units that it has opened & \Prenew{} does not notice when a unit stops being shared \\
\bottomrule
\end{tabularx}
\caption{The policies of \S\ref{sec:policies-default}. Each extends the previous one.}
\label{tab:policies}
\end{table}

\paragraph{\Pfollow.}
\Pfollow{} migrates a unit to a NUMA node that uses it, unless the unit's home node still uses it. At a key fault, it distinguishes two cases. In the first case, the scheduler last migrated the faulting thread from the home node of the unit, and the unit has not migrated since. This thread most likely accesses data that it was already using, so \Pfollow{} migrates the unit to the node of this thread at once, without an observation window. In every other case, \Pfollow{} requests an observation window and makes its decision at its end. If the home node has not
accessed the unit during the window, the unit is misplaced, and \Pfollow{} migrates it. It moves the unit to the node that has accessed it or, if several nodes have, to the one among them that holds the least memory of the process. If the home node and at least one other node have accessed the unit, the unit is
\emph{shared}: no placement makes it local to all the threads that use it. \Pfollow{} then
leaves the unit on its home node and opens it, which ends key faults on this unit. After a migration, the allowed set of a unit contains only its new home node, so the next access from another node takes a key fault again.
 If a second window follows, \Pfollow{} does not migrate the unit again: it opens it. There is one exception: if the former node of the unit uses it again while its new home node does not, \Pfollow{} returns the unit there, once.

\paragraph{\Prenew.}
Apart from the just-mentioned exception, the decisions of \Pfollow{} are final, which is a problem for programs whose access patterns change over time. Migrating a unit every time another node accesses it is not a solution,
since data that several threads access in turn would bounce between nodes. \Prenew{} therefore lets a unit migrate again, but not too often. It handles a unit as \Pfollow{} does, with one difference: once a unit has spent 1\,s on its new home node, a window can migrate it again. The delay of 1\,s is NB's default minimum scan period setting. When a unit should migrate again before this delay has elapsed, \Prenew{} opens it, as \Pfollow{} does.

\paragraph{\Precheck.}
\Prenew{} does not notice when a unit stops being shared. Once it has
opened a shared unit, accesses to the unit cause no more key faults, so the
unit stays where it is even if a single node then uses it. \Precheck{} therefore asks for a recheck (\S\ref{sec:interface}) of each unit that it has opened. After a recheck, the next access from another node
takes a key fault and starts a new observation window, at the end of which
\Precheck{} decides again where the unit should be. Each recheck costs a key fault for every node that uses the unit, and a program can have many
open units. \Precheck{} therefore waits between a few seconds and 51.2\,s, the longest delay that a policy can request, before it rechecks a unit. It also varies these delays from one unit to another,
based on a hash of the address of the unit, which spreads the rechecks over
time.

\subsection{Carrefour's Rules}
\label{sec:policies-other}

Carrefour~\cite{carrefour} is a NUMA placement system that observes memory accesses with
hardware sampling. For each page on which samples fall, it chooses between migrating a page that a single NUMA node accesses, interleaving pages that several nodes access, and replicating
pages that are only read. \emph{Carrefour's rules} are a policy that applies these rules to key faults. Like Carrefour, they enable each of these actions based on global metrics, with the thresholds of Carrefour: the rate of memory accesses, the shares of local accesses and of reads, and the imbalance of memory traffic between nodes.  AMD-2n512c has no counter for local accesses, so migration is always enabled there. Our policy differs from Carrefour in two ways. First, Carrefour makes its decisions for each 4\,KiB page, from the
samples of one second, whereas our policy makes them for each unit, from the set of nodes that
take key faults on the unit during one second. Second, accesses to an open unit cause no key fault, so our policy rechecks the units that it leaves open. Carrefour makes its decisions every second, and it samples four times less often after a second with fewer than ten migrations or replications. Our policy thus rechecks an open unit about once per second, or four times less often if it makes fewer than ten such actions in its first second. It rechecks a replicated unit after 51.2\,s.
 Unlike \Prenew{} and \Precheck, Carrefour's rules never migrate a unit at its first fault: they first observe it for one second.

\subsection{A Specialized Policy: Replication}
\label{sec:policies-copy}

The replication policy is specialized: it targets programs that build a large data structure once, often in a single thread, and then read it from all their threads, for example an index from which they answer queries. Migration cannot place
such memory well: wherever a page is, the threads of the other NUMA nodes access it remotely. The
\emph{replication} policy instead keeps one replica of such memory on each node that reads it.
When an observation window shows that several nodes access a unit, this policy asks our kernel to replicate the unit on these nodes. It leaves all other decisions to \Pfollow. Key
faults report which nodes access a unit, but not whether they write to it. Our kernel therefore first write-protects the unit for one period, and it cancels the replication if a write occurs. Otherwise, it creates one read-only replica per node. Threads read the replica of their node through per-node page tables. When a thread later writes to
the unit, our kernel first removes the replicas, and the policy does not ask to replicate this
unit again. Replicas are charged to the memory cgroup of the process. Our kernel discards them first when this cgroup reaches its limit or when the machine runs short of memory.

%% file: sections/06-implementation.tex
\section{Implementation}
\label{sec:impl}

We implemented \sys in Linux 7.2.8. Our patch adds 9{,}223 lines of code to the kernel, in nine new files and in hooks in 37 existing files. Unmodified Linux gives the same key to all the pages of a memory mapping, a range of addresses such as one that \texttt{mmap} creates, whereas \sys needs one key per unit. Our kernel therefore keeps a 64-byte record per unit, with the NUMA nodes observed during its window. Every page-table entry that our kernel writes gets its key from the record of its unit. The record also contains the state of the unit and 64 bits reserved for the policy (\S\ref{sec:interface}).

A process opts in to \sys through a new operation of the \texttt{prctl} system call, which requires no privilege. We issue it from a small library loaded with \texttt{LD\_PRELOAD}, so programs run unmodified. \sys then tracks the private anonymous mappings of the process that are at least 1\,MiB long, which include the large blocks that \texttt{malloc} obtains with \texttt{mmap}. It does not track the stack of the main thread, nor the heap segment, which \texttt{malloc} uses only for small allocations. Once a process has opted in, NB no longer scans its memory or places its threads. \Pfollow, \Prenew, and \Precheck{} are 141, 180, and 283 lines of eBPF code, respectively. The replication policy is 196 lines, Carrefour's rules are 773 lines plus a user-space daemon that reads the performance counters, and NB itself, which we rewrote as a policy (\S\ref{sec:eval-cost}), is 989 lines long.

%% file: sections/07-evaluation.tex
\section{Evaluation}
\label{sec:eval}

Our evaluation answers six questions. How much faster than NB are \Prenew{} and \Precheck{} on machines with four NUMA nodes (\S\ref{sec:eval-main})? Is this speedup due to key faults or to the decisions of our policies (\S\ref{sec:eval-signal})? Does it extend to two-node machines and to other scenarios (\S\ref{sec:eval-lines})? How do key faults compare with the hardware sampling of Carrefour (\S\ref{sec:eval-carrefour})? What does replication bring (\S\ref{sec:eval-copy})? What is the overhead of \sys, and which policy suits which workload (\S\ref{sec:eval-cost})?

\subsection{Experimental Setup}
\label{sec:eval-setup}

We describe our testbed. We then define our methodology.

\begin{figure*}[t]
\centering
\includegraphics{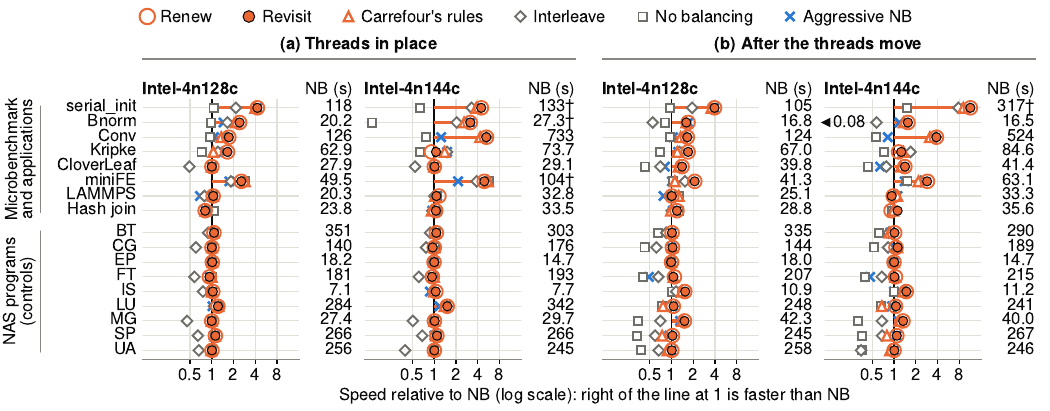}
\caption{The settings on Intel-4n128c and Intel-4n144c, for each program: speed relative to NB (the vertical line at 1). \offaxis: the speed of no balancing is left of the axis, at the value shown. \dag: the run time of NB varies widely across runs (\S\ref{sec:eval-main}).}
\label{fig:main}
\end{figure*}

\paragraph{Machines.}
We use five machines, three with two NUMA nodes and two with four nodes, and on all of them a NUMA node is a processor socket, with two CPUs per core. The name of a machine gives its vendor, its number of NUMA nodes, and its number of CPUs: Intel-4n128c has four nodes and 128 CPUs. Intel-2n64c and Intel-4n128c have Xeon Gold 6130 processors, Intel-2n104c Xeon Gold 5320, Intel-4n144c Xeon Gold 6240L, and AMD-2n512c EPYC 9754. A NUMA node has 96\,GiB of memory on Intel-2n64c, 192\,GiB on Intel-2n104c and Intel-4n128c, 512\,GiB on AMD-2n512c, and 1.5\,TiB on Intel-4n144c.  
 All machines
run Linux 7.2.8 with our patch, on Debian 13, with the \emph{performance} governor.
Unless stated otherwise, transparent huge pages are set to \texttt{always}, the default of Debian, so a unit is a 2\,MiB huge page where possible.

\paragraph{Programs.}
\looseness=-1 We use 16 parallel programs, in two groups, and one microbenchmark. The first group contains
seven applications: (i)~Bnorm, a batch normalization with the shape of the first one in ResNet-50~\cite{resnet}, and (ii)~Conv, the convolution layers of ResNet-50, both from the oneDNN library~\cite{onednn},
(iii)~Kripke~\cite{kripke}, a particle-transport application, (iv)~CloverLeaf~\cite{cloverleaf},
a hydrodynamics application, (v)~miniFE~\cite{minife}, a finite-element application,
(vi)~LAMMPS~\cite{lammps}, a molecular-dynamics simulator, and (vii)~the hash join benchmark of the evaluation of Mitosis~\cite{mitosis}. The second group contains nine OpenMP programs of the NAS Parallel Benchmarks~\cite{npb} with their class D inputs (all but DC, which has no class D input). The NAS programs initialize
their data in parallel, so first touch places their memory well as long as their threads do not
move. We use them as \emph{controls}. When threads stay in place, a policy
has little to repair and mostly shows its overhead. After their threads
move, their in-place run time is the target to restore. The microbenchmark,
\emph{serial\_init}, is the opposite extreme: a single thread initializes memory on which all
threads then compute. We report it separately and exclude it from all averages. For the replication policy, we use five more programs, which
read a large data structure from all their threads: XSBench~\cite{xsbench}, a neutron-transport kernel, and similarity search with Faiss~\cite{faiss} on two kinds of indexes, with hnswlib~\cite{hnswlib}, and with Annoy~\cite{annoy}. Each program runs alone on the machine,
with one thread per CPU unless stated otherwise.

\begin{table}[t]
\centering\footnotesize
\setlength{\tabcolsep}{3.6pt}
\newcommand{\rh}[1]{\multicolumn{1}{c}{\rlap{\rotatebox{62}{#1}}}}
\newcommand{\rhh}[2]{\multicolumn{1}{c}{\rlap{\kern-7.2pt\raisebox{0pt}[\height][0pt]{\rotatebox{62}{\begin{tabular}[t]{@{}c@{}}#1\\[-0.5pt]#2\end{tabular}}}}}}
\begin{tabularx}{\columnwidth}{@{}X*{6}{wc{0.74cm}}@{\hspace{9pt}}}
 & \rhh{Aggressive}{NB} & \rh{No balancing} & \rh{Interleave} & \rhh{Carrefour's}{rules} & \rh{\Prenew} & \multicolumn{1}{c@{\hspace{9pt}}}{\rlap{\rotatebox{62}{\Precheck}}} \\
\midrule
\multicolumn{7}{@{}l}{\emph{In place}} \\
\quad Intel-2n64c & 1.04 & 1.03 & \cellcolor{hmdn!15}0.93 & \cellcolor{hmup!18}1.09 & \cellcolor{hmup!24}1.12 & \cellcolor{hmup!26}1.13 \\
\quad Intel-2n104c & 1.00 & 1.02 & 0.98 & 1.05 & \cellcolor{hmup!18}1.09 & \cellcolor{hmup!14}1.07 \\
\quad AMD-2n512c & 1.03 & 1.02 & 1.00 & \cellcolor{hmup!12}1.06 & 1.02 & 1.02 \\
\quad Intel-4n128c & \cellcolor{hmup!12}1.06 & \cellcolor{hmup!16}1.08 & \cellcolor{hmdn!32}0.86 & \cellcolor{hmup!31}1.16 & \cellcolor{hmup!40}1.21 & \cellcolor{hmup!40}1.21 \\
\quad Intel-4n144c\dag & \cellcolor{hmup!35}1.18 & 0.98 & \cellcolor{hmup!12}1.06 & \cellcolor{hmup!63}1.35 & \cellcolor{hmup!68}1.38 & \cellcolor{hmup!68}1.38 \\
\addlinespace[2pt]
\multicolumn{7}{@{}l}{\emph{Moved}} \\
\quad Intel-2n64c & 0.96 & \cellcolor{hmdn!72}0.71 & \cellcolor{hmdn!13}0.94 & 1.05 & \cellcolor{hmup!16}1.08 & \cellcolor{hmup!16}1.08 \\
\quad Intel-2n104c & 0.98 & \cellcolor{hmdn!52}0.78 & 0.95 & 1.04 & \cellcolor{hmup!14}1.07 & \cellcolor{hmup!14}1.07 \\
\quad AMD-2n512c & 1.04 & \cellcolor{hmdn!52}0.78 & \cellcolor{hmup!27}1.14 & \cellcolor{hmup!24}1.12 & \cellcolor{hmup!36}1.19 & \cellcolor{hmup!38}1.20 \\
\quad Intel-4n128c & 1.00 & \cellcolor{hmdn!85}0.66 & \cellcolor{hmdn!27}0.88 & \cellcolor{hmup!20}1.10 & \cellcolor{hmup!50}1.27 & \cellcolor{hmup!50}1.27 \\
\quad Intel-4n144c & 0.98 & \cellcolor{hmdn!85}0.55 & 0.99 & \cellcolor{hmup!35}1.18 & \cellcolor{hmup!55}1.30 & \cellcolor{hmup!58}1.32 \\
\addlinespace[2pt]
\multicolumn{7}{@{}l}{\emph{Free}} \\
\quad Intel-2n64c & 1.02 & 0.99 & \cellcolor{hmdn!13}0.94 & 1.05 & \cellcolor{hmup!12}1.06 & 1.05 \\
\quad Intel-2n104c & \cellcolor{hmup!12}1.06 & 1.04 & 1.04 & \cellcolor{hmup!16}1.08 & \cellcolor{hmup!16}1.08 & \cellcolor{hmup!20}1.10 \\
\quad AMD-2n512c & 1.03 & \cellcolor{hmup!12}1.06 & \cellcolor{hmup!16}1.08 & \cellcolor{hmup!20}1.10 & \cellcolor{hmup!18}1.09 & \cellcolor{hmup!14}1.07 \\
\quad Intel-4n128c & 1.02 & 1.05 & \cellcolor{hmdn!15}0.93 & \cellcolor{hmup!24}1.12 & \cellcolor{hmup!33}1.17 & \cellcolor{hmup!31}1.16 \\
\quad Intel-4n144c & \cellcolor{hmup!27}1.14 & 0.95 & \cellcolor{hmup!31}1.16 & \cellcolor{hmup!50}1.27 & \cellcolor{hmup!48}1.26 & \cellcolor{hmup!35}1.18 \\
\addlinespace[2pt]
\multicolumn{7}{@{}l}{\emph{Container moves}} \\
\quad Intel-2n64c & 0.97 & \cellcolor{hmdn!69}0.72 & 0.97 & 1.01 & 1.04 & 1.04 \\
\quad Intel-2n104c & 0.99 & \cellcolor{hmdn!49}0.79 & \cellcolor{hmup!22}1.11 & 1.01 & 1.03 & 1.03 \\
\quad AMD-2n512c & 1.03 & \cellcolor{hmdn!75}0.70 & \cellcolor{hmup!26}1.13 & 1.04 & \cellcolor{hmup!12}1.06 & \cellcolor{hmup!12}1.06 \\
\quad Intel-4n128c & 0.98 & \cellcolor{hmdn!60}0.75 & \cellcolor{hmdn!15}0.93 & 1.05 & \cellcolor{hmup!29}1.15 & \cellcolor{hmup!35}1.18 \\
\quad Intel-4n144c & 0.99 & \cellcolor{hmdn!47}0.80 & 1.01 & \cellcolor{hmup!12}1.06 & \cellcolor{hmup!24}1.12 & \cellcolor{hmup!27}1.14 \\
\addlinespace[2pt]
\multicolumn{7}{@{}l}{\emph{Container grows}} \\
\quad Intel-2n64c & 0.98 & \cellcolor{hmdn!58}0.76 & 0.99 & 1.05 & 0.98 & 0.97 \\
\quad Intel-2n104c & 0.97 & \cellcolor{hmdn!60}0.75 & \cellcolor{hmup!16}1.08 & \cellcolor{hmup!14}1.07 & 0.95 & 0.99 \\
\quad AMD-2n512c & \cellcolor{hmdn!13}0.94 & \cellcolor{hmdn!58}0.76 & \cellcolor{hmup!33}1.17 & \cellcolor{hmup!26}1.13 & \cellcolor{hmdn!34}0.85 & \cellcolor{hmdn!27}0.88 \\
\quad Intel-4n128c & 0.96 & \cellcolor{hmdn!85}0.60 & 1.02 & \cellcolor{hmup!16}1.08 & \cellcolor{hmup!20}1.10 & \cellcolor{hmup!31}1.16 \\
\quad Intel-4n144c & \cellcolor{hmdn!32}0.86 & \cellcolor{hmdn!85}$\leq$0.23\ddag & \cellcolor{hmup!27}1.14 & \cellcolor{hmdn!20}0.91 & \cellcolor{hmdn!37}0.84 & \cellcolor{hmup!20}1.10 \\
\bottomrule
\end{tabularx}
\caption{Speed of each setting relative to NB: geometric mean, over the 16 programs, of the run time of NB divided by that of the setting. Cells are green above 1 (faster than NB), red below, and not shaded within 5\% of NB. \dag: as in Figure~\ref{fig:main}. \ddag: Six of the 16 programs did not finish within 30\,min.}
\label{tab:settings}
\end{table}

\paragraph{Scenarios.}
A \emph{scenario} defines where the threads of a program run during an experiment. We use five scenarios. In the \emph{in-place} scenario, each thread is pinned to one CPU for
the whole run. In the \emph{moved} scenario, each thread starts pinned to one CPU. Once during the run, we migrate each thread to a CPU of the next NUMA node, one thread per CPU, so the memory that was local to a thread becomes remote. In the \emph{free} scenario, threads are not pinned, and the scheduler places them. The last two scenarios reproduce what an orchestrator does when it
changes the CPU set of a container. In the \emph{container moves} scenario, the program runs
one thread per CPU in a CPU set that covers half of the NUMA nodes, and we then change the CPU
set to the other half. In the \emph{container grows} scenario, the program starts one thread per CPU of the machine, all confined to the CPUs of one node, and we then extend its CPU set to all nodes. In both cases, the memory of the container does not move with its CPU set: the setting under test must repair the placement. Threads move once, at a point that is fixed for each program. For the NAS programs, it is the beginning of the timed computation, so every setting has the whole measured run to repair the placement. A \emph{configuration} is a program in a scenario on a machine.

\paragraph{Settings.}
A \emph{setting} determines where the kernel allocates the memory of a program and how it migrates this memory afterwards, if at all. We compare seven settings, three of which are policies of \S\ref{sec:policies}.
\emph{NB} is the NUMA balancing of the kernel with its default parameters (\S\ref{sec:background}), for a process that does not opt in to \sys. NB runs on our patched kernel, like every setting, and is our baseline.
\emph{Aggressive NB} is the same NB with its parameters set to scan faster. Its scan starts after 100\,ms instead of 1\,s, and its scan size is 4\,GiB instead of 256\,MiB.
Its minimum scan period is 1\,s, the lowest that the kernel allows for a scan size this large. Aggressive NB thus scans up to 4\,GiB per second, where the defaults allow 2.5\,GiB.  \emph{No
balancing} disables NB and leaves every page where first touch allocated it. \emph{Interleave}
allocates the pages of a program round-robin across all nodes. The last three settings are policies of \sys: \emph{Carrefour's rules}, \emph{\Prenew}, and \emph{\Precheck}. \Pfollow{} is not among them, since it is only a building block for \Prenew{} and \Precheck, but we use it to compare key faults with hinting faults (\S\ref{sec:eval-signal}). We evaluate the replication policy on the read-mostly programs that it targets (\S\ref{sec:eval-copy}).

\paragraph{Methodology.}
We run each configuration three times under each setting and report the median run time. For a set of programs, we report the geometric mean of the run time of NB divided by that of the setting. We consider two
results equivalent when they differ by 5\% or less, and we call a setting
faster or slower than another only beyond this threshold.

\subsection{Performance on Four-Node Machines}
\label{sec:eval-main}

Placement matters most on machines with four NUMA nodes, where three quarters of the memory is remote to any thread. Figure~\ref{fig:main} compares the settings on our two machines of this kind for each program, in place (a) and after a move (b).   Table~\ref{tab:settings} gives the geometric mean of each setting over the 16 programs, for every scenario and machine. \Precheck's mean over the 16 programs is within 5\% of that of \Prenew{} in 22 of the 25 rows of Table~\ref{tab:settings} (\S\ref{sec:eval-lines}). We detail the results of \Precheck, which extends \Prenew{} (\S\ref{sec:policies-default}).

\paragraph{Threads in place.}
With threads in place (Figure~\ref{fig:main}(a)), \Prenew{} and \Precheck{} are both 1.21$\times$ and 1.38$\times$ faster than NB on Intel-4n128c and Intel-4n144c, respectively, on average over the 16 programs (Table~\ref{tab:settings}). Under \Precheck, this speedup comes from the applications, which run 1.47$\times$ and 1.93$\times$ faster on average, while the NAS controls stay within 7\% of their speed under NB. Two programs are slower under \Precheck{} than under NB on these machines. The first is FT, which is 1.06$\times$ to 1.12$\times$ slower than under NB in place on our five machines. One of the transforms of FT is parallelized along a different dimension than the rest of the program. Half or more of one large array thus changes node each iteration, and \Precheck{} migrates it back and forth. The second is the hash join on Intel-4n128c, which is 1.24$\times$ slower than under NB. One thread allocates all its memory, and all threads then read all of it. \Precheck{} migrates 1.9\,GiB of this memory to other nodes, and on this machine the hash join is slower when its memory is spread out, as with interleaving.

To understand the speedup of \Precheck, we compare its
performance with that of no balancing (the squares of
Figure~\ref{fig:main}(a)). The first issue is memory that first touch misplaces. With no
balancing, Bnorm, Conv, and Kripke, like serial\_init, are more than 1.6$\times$ slower than under \Precheck{} on both machines. Like the hash join, these three applications have at least 98\% of their memory on a single NUMA node, while their threads run on all four nodes.
 NB does not correct such placements in time because its
scan is too slow: by its own counters, the scan covers less than a third of the memory of
serial\_init and of Bnorm during a whole run. The second issue is NB
itself, which slows programs whose memory is already well placed. The
clearest case is miniFE: NB migrates over 60\% of its memory, while miniFE runs 2.89$\times$ and 5.66$\times$ faster with no balancing than under NB, and 2.56$\times$ and 4.94$\times$ faster under \Precheck{} than under NB.

\paragraph{Threads moved.}
After threads move (Figure~\ref{fig:main}(b)), \Precheck{} is 1.27$\times$ and 1.32$\times$ faster than NB on the two machines: the applications run 1.48$\times$ and 1.64$\times$ faster on average, and the NAS controls run 1.12$\times$ faster on both machines. NB discovers the misplaced memory at the pace of its scan, whereas \Precheck{} migrates each unit at its first key fault (\S\ref{sec:policies-default}). The NAS controls show that \Precheck{} recovers nearly all the performance lost to the move. They run as fast after the move as in place, within 2.5\% on average on every machine. The exception is IS, up to 17\% slower than in place: its runs last a few seconds, too short to amortize the migration of all its memory (33\,GiB). After the move, a single program is slower under \Precheck{} than under NB on these two machines: LAMMPS on Intel-4n144c, which is 1.07$\times$ slower. The run time of NB varies across runs for some programs (\dag\ in Figure~\ref{fig:main}), so we ran NB six to eight more times on the configurations with the largest gains. Even against the fastest run of NB for each program, \Precheck{} remains 1.19$\times$ and 1.31$\times$ faster with threads in place and 1.20$\times$ and 1.25$\times$ faster after a move.

\subsection{Contribution of Key Faults}
\label{sec:eval-signal}

\Prenew{} and \Precheck{} differ from NB in two ways: they react to key faults instead of hinting faults, and they make different decisions. Two experiments show that their performance gains over NB come mostly from key faults. The first shows that making the scan of NB faster is not enough to match these gains: NB remains slower than our policies after a move. The second runs \Pfollow, their building block, on key faults and on hinting faults, so that only the faults differ.

\begin{table}[t]
\centering\footnotesize
\setlength{\tabcolsep}{2.2pt}
\begin{tabularx}{\columnwidth}{@{}Xccccccc}
\toprule
 & \multicolumn{5}{c}{NB, by scan size} & & \\
\cmidrule(lr){2-6}
 & 512\,MiB & 1\,GiB & 4\,GiB & 8\,GiB & 16\,GiB & \Prenew{} & \Precheck{} \\
\midrule
\multicolumn{8}{@{}l}{\emph{In place}} \\
\quad Intel-2n64c & 0.99 & 1.01 & 1.04 & 1.03 & 1.04 & \cellcolor{hmup!24}1.12 & \cellcolor{hmup!26}1.13 \\
\quad Intel-2n104c & 0.99 & 0.99 & 1.00 & 1.02 & 1.05 & \cellcolor{hmup!18}1.09 & \cellcolor{hmup!14}1.07 \\
\quad AMD-2n512c & 1.01 & 1.00 & 1.03 & 1.03 & 1.01 & 1.02 & 1.02 \\
\quad Intel-4n128c & 1.01 & 1.04 & \cellcolor{hmup!12}1.06 & \cellcolor{hmup!24}1.12 & \cellcolor{hmup!14}1.07 & \cellcolor{hmup!40}1.21 & \cellcolor{hmup!40}1.21 \\
\quad Intel-4n144c & 0.98 & \cellcolor{hmup!18}1.09 & \cellcolor{hmup!35}1.18 & \cellcolor{hmup!24}1.12 & \cellcolor{hmup!40}1.21 & \cellcolor{hmup!68}1.38 & \cellcolor{hmup!68}1.38 \\
\addlinespace[2pt]
\multicolumn{8}{@{}l}{\emph{Moved}} \\
\quad Intel-2n64c & 0.99 & 0.97 & 0.96 & 0.96 & \cellcolor{hmdn!17}0.92 & \cellcolor{hmup!16}1.08 & \cellcolor{hmup!16}1.08 \\
\quad Intel-2n104c & 1.01 & 1.00 & 0.98 & 0.97 & \cellcolor{hmdn!13}0.94 & \cellcolor{hmup!14}1.07 & \cellcolor{hmup!14}1.07 \\
\quad AMD-2n512c & \cellcolor{hmup!12}1.06 & \cellcolor{hmup!14}1.07 & 1.04 & \cellcolor{hmup!18}1.09 & \cellcolor{hmdn!17}0.92 & \cellcolor{hmup!36}1.19 & \cellcolor{hmup!38}1.20 \\
\quad Intel-4n128c & 1.02 & 0.99 & 1.00 & 1.04 & \cellcolor{hmdn!32}0.86 & \cellcolor{hmup!50}1.27 & \cellcolor{hmup!50}1.27 \\
\quad Intel-4n144c & 1.04 & 1.01 & 0.98 & 0.98 & \cellcolor{hmdn!32}0.86 & \cellcolor{hmup!55}1.30 & \cellcolor{hmup!58}1.32 \\
\bottomrule
\end{tabularx}
\caption{NB with larger scan sizes: speed relative to NB at its defaults (scan size 256\,MiB), geometric mean over the 16 programs. The 4\,GiB column is aggressive NB, and the last two columns are \Prenew{} and \Precheck, all three as in Table~\ref{tab:settings}.}
\label{tab:sweep}
\end{table}

\begin{figure}[t]
\centering
\includegraphics{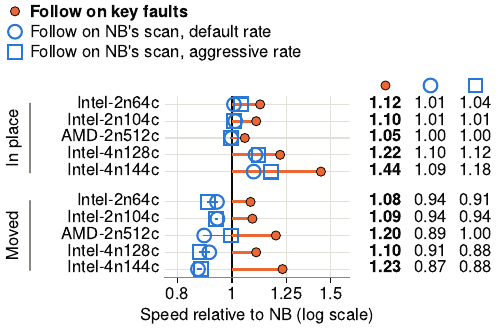}
\caption{\Pfollow{} driven by key faults and by the scan of NB: speed relative to NB, geometric mean over the 16 programs. The columns on the right give the plotted speeds as numbers.}
\label{fig:signal}
\end{figure}

\paragraph{NB with a faster scan.}
Table~\ref{tab:sweep} reports the mean speed of NB with five larger scan sizes. For each size, the scan starts within 500\,ms, and we lower the minimum scan period to the smallest value that the kernel allows: 200\,ms for 512\,MiB, 500\,ms for 1\,GiB, and 1\,s from 4\,GiB on. NB can thus scan up to 2.5 and 2\,GiB per second with the two smallest sizes, no more than at its defaults, and up to 4, 8, and 16\,GiB per second with the three largest. After a move, no scan size makes NB more than 5\% faster than at its defaults, except on
AMD-2n512c (1.09$\times$ at best). At 16\,GiB, NB is even slower than at its defaults on every machine. These means hide gains and losses: aggressive NB is more than 5\% faster than NB at its defaults in 21 of the 80 cases (16 programs on five machines), and more than 5\% slower in 20.  \Prenew{} and \Precheck{} are 1.06$\times$ to 1.27$\times$ faster than NB at its best scan size. With threads in place, a faster scan makes NB up to 1.21$\times$ faster on the two four-node machines, where both policies remain faster than NB at every scan size, as on Intel-2n64c. On Intel-2n104c and AMD-2n512c, NB with the largest scan size is equivalent to them. A faster scan also degrades tail latency (\S\ref{sec:eval-cost}).

\paragraph{One policy on two signals.}
We choose \Pfollow{} (\S\ref{sec:policies-default}) for this experiment because it is simple enough to run on the hinting faults of NB as well as on key faults. On hinting faults, the process uses no protection key: the policy receives each hinting fault through \texttt{hint\_fault}. \Pfollow{} migrates the unit immediately if the faulting thread has recently been migrated from the home node of the unit. Otherwise, it cannot request an observation window, since a hinting fault cannot start one. It instead collects the nodes of the hinting faults on the unit for 100\,ms, and it makes its decision at the first hinting fault after this delay. Like NB, it thus needs at least two hinting faults on a unit to migrate it. We run \Pfollow{} on the scan of NB at its default rate and at that of aggressive NB.

Figure~\ref{fig:signal} shows the speed of \Pfollow{} relative to NB, on average over the 16
programs. After a move, \Pfollow{} is 1.15$\times$ to 1.41$\times$
faster on key faults than on the scan of NB, at either scan rate, on all five machines. With threads in place, it is 1.08$\times$ to 1.32$\times$ faster on key faults on the four Intel machines, and equivalent on AMD-2n512c, where no setting gains much in place (Table~\ref{tab:settings}). After a move, this advantage holds without the immediate migration of the memory of a thread that has just moved. When we disable it on key faults only, \Pfollow{} on key faults is still 1.06$\times$ to 1.14$\times$ faster than NB, against 1.08$\times$ to 1.23$\times$ with it.

\subsection{Other Machines and Scenarios}
\label{sec:eval-lines}

Table~\ref{tab:settings} also covers the two-node machines and three more scenarios. \Prenew{} and \Precheck{} are each faster than NB in 18 of the 25 rows. \Precheck{} is slower in one row and \Prenew{} in two, all in the scenario in which the container grows. On the machines with two NUMA nodes, our policies gain less over NB than on the four-node machines. 

The free scenario tests a design choice of \sys: NB places threads as well as memory, whereas
our policies only place memory and leave threads to the scheduler (\S\ref{sec:discussion}).
With free threads, \Prenew{} and \Precheck{} are nevertheless never slower than NB, and up to 1.26$\times$ faster. 

When the container moves, \Prenew{} and \Precheck{} are faster than NB on the four-node machines, and equivalent to NB or faster on the two-node machines.
The container that grows is harder for our policies. \Prenew{} and \Precheck{} are 1.18$\times$ and 1.14$\times$ slower than NB on AMD-2n512c, and \Prenew{} is 1.19$\times$ slower on Intel-4n144c, where \Precheck{} is 1.10$\times$ faster.  These losses come from the decisions of our policies
rather than from key faults: on AMD-2n512c, Carrefour's rules, on the same key faults, are
1.13$\times$ faster than NB. Overall, interleaving or Carrefour's rules are over 5\% faster than \Precheck{} in six rows of Table~\ref{tab:settings}, five of them in the container scenarios.

\Prenew{} and \Precheck{} differ only in the rechecks of \Precheck{} (\S\ref{sec:policies-default}), which matter when the container grows. In this scenario, nearly all the units of LU on Intel-4n144c end up open under \Prenew, mostly because they should migrate a second time before its delay of 1\,s has elapsed. \Prenew{} never looks at an open unit again, whereas \Precheck{} rechecks it, and LU runs 4.0$\times$ faster under \Precheck{} than under \Prenew.  Rechecks also have a cost: on Intel-2n64c, \Prenew{} is faster than \Precheck{} on six of the 16 programs, by up to 1.45$\times$.

\subsection{Comparison with Carrefour}
\label{sec:eval-carrefour}

Carrefour (\S\ref{sec:policies-other}) relies on hardware sampling. We evaluate Carrefour's rules on key faults, then a port of Carrefour.

\paragraph{Carrefour's rules on key faults.}
Table~\ref{tab:settings} includes Carrefour's rules. They are slower than NB in a single row of the 25, the container that grows on Intel-4n144c. 

\begin{figure}[t]
\centering
\includegraphics{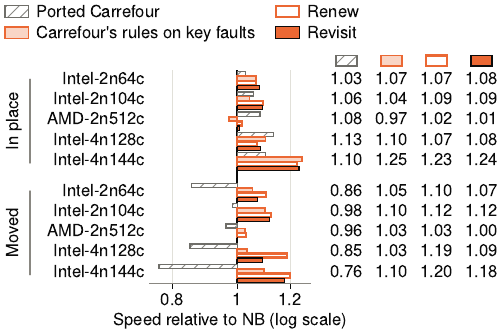}
\caption{Ported Carrefour, Carrefour's rules on key faults, \Prenew, and \Precheck, without huge pages: speed relative to NB (geometric mean over the 16 programs).}
\label{fig:carrefour}
\end{figure}

\paragraph{Ported Carrefour.}
We ported the kernel module of Carrefour, as its authors released it, to Linux 7.2.8. It was written for the IBS sampling facility of AMD processors, and we ported it to PEBS, its equivalent on Intel processors. It applies its original algorithm and thresholds, and it requests its original sampling rates. Its page replication requires a modified kernel that its authors released separately. We did not port that kernel, and we disable replication, as the documentation of Carrefour prescribes. Carrefour operates on 4\,KiB pages, so this whole experiment runs without huge pages.

Figure~\ref{fig:carrefour} compares four settings on the 16 programs, in place and after a move, on our five machines: ported Carrefour, Carrefour's rules on key faults, \Prenew, and \Precheck. With threads in place, no approach is ahead everywhere: the three policies on key faults are equivalent to ported Carrefour on the two Intel two-node machines and 1.12$\times$ to 1.13$\times$ faster on Intel-4n144c, but up to 1.11$\times$ slower on AMD-2n512c, and \Prenew{} is 1.06$\times$ slower on Intel-4n128c. After a move, ported Carrefour is slower than NB on eight to eleven of the 16 programs, by up to 3.13$\times$ on Bnorm. On average, it is equivalent to NB on Intel-2n104c and AMD-2n512c, and 1.17$\times$ to 1.31$\times$ slower on the three other machines. Carrefour's rules are then 1.07$\times$ to 1.44$\times$ faster than ported Carrefour: key faults also benefit a policy that others designed. Carrefour's rules replicate memory in CG, Conv, and the hash join, which ported Carrefour does not do here. Without the programs in which they replicate, they are still 1.07$\times$ to 1.36$\times$ faster. Ported Carrefour only migrates the pages on which its samples fall, and it tracks at most 30{,}000 pages per second. After a move, ported Carrefour thus repairs the placement at most at this pace, whereas key faults report every first access to a misplaced unit. On the Intel machines, Linux also limited the time spent in sampling interrupts, which reduced the sampling rate of ported Carrefour.

\begin{figure}[t]
\centering
\includegraphics{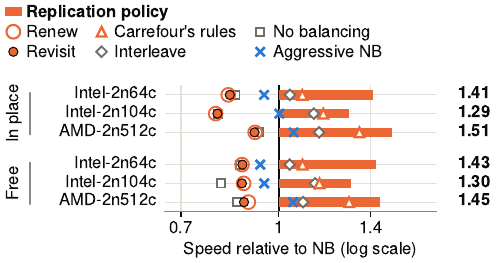}
\caption{The replication policy (the bars, with their values) and the other settings on five read-mostly programs: speed relative to NB, geometric mean over the five programs.}
\label{fig:copy}
\end{figure}

\subsection{Replication}
\label{sec:eval-copy}

NB can only migrate pages, whereas a policy of \sys can also replicate memory (\S\ref{sec:policies-copy}). We evaluate the replication policy on the
five read-mostly programs of \S\ref{sec:eval-setup}, in place and with free threads, on the
three two-node machines (Figure~\ref{fig:copy}). This experiment is a case study,
which does not cover machines with four nodes or data that is written often. The replication
policy is 1.29$\times$ to 1.51$\times$ faster than NB, and 1.14$\times$ to
1.37$\times$ faster than interleaving, the best setting without a policy. 
\Prenew{} and \Precheck{} do not suit these programs: they can only migrate shared memory or
leave it in place, and they are 1.09$\times$ to 1.26$\times$ slower than NB.
Replication costs memory: a unit that $n$ nodes read is stored $n$ times.

\subsection{Costs and Trade-offs}
\label{sec:eval-cost}

We first measure the overhead of \sys. We then compare our policies when access patterns change during a run. Finally, we measure the tail latency of memcached~\cite{memcached} under each setting.

\begin{figure*}[t]
\centering
\includegraphics{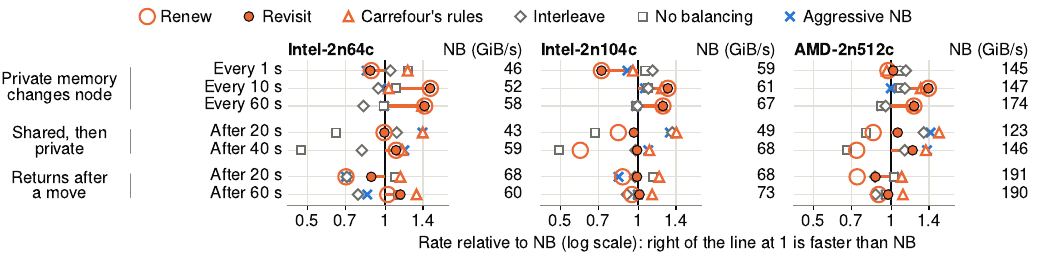}
\caption{A microbenchmark whose access pattern changes during the run: processing rate relative to NB.}
\label{fig:phases}
\end{figure*}

\paragraph{Overhead.}
For a process that does not opt in to \sys, our kernel adds no measurable overhead. Under NB, the geometric mean of the run times of our 16 programs in place differs by at most 0.41\% between our kernel and the unmodified Linux 7.2.8. With free threads, the scenario in which NB also places threads, NB written as an eBPF policy (\S\ref{sec:impl}) performs like the NB of the kernel: on Intel-2n104c, each of the 16 programs runs within 3.6\% of its run time under the NB of the kernel. For a
process that opts in, a key fault on a 2\,MiB unit takes 3.6 to 5.2\,$\mu$s, against 200\,$\mu$s or more for the migration of the unit. If transparent huge pages are disabled, units are eight times smaller, so a program takes more key faults. The experiment of Figure~\ref{fig:carrefour} runs without huge pages: on average over the 16 programs, \Prenew{} and \Precheck{} \looseness=-1 are still never slower than NB there, and up to 1.24$\times$ faster.

\paragraph{Changing access patterns.}
\Prenew{} and \Precheck{} have close means over our 16 programs in most rows of Table~\ref{tab:settings}. They differ more when access patterns change during a run, as a second microbenchmark shows on the three two-node machines (Figure~\ref{fig:phases}). Its threads repeatedly process slices of a large array, in three kinds of patterns. In the first kind, each slice is private to one thread, and every 1, 10, or 60\,s, a thread of another NUMA node takes it over. In the second kind, the threads of two nodes share a slice for 20 or 40\,s, after which a single node uses it. In the third kind, the threads move to the other node after 20 or 60\,s. After the same time again, each slice returns to a thread of the node that held it first.

When private memory changes node every 10 or 60\,s, \Prenew{} and \Precheck{} both
follow it, and they are 1.22$\times$ to 1.49$\times$ faster than NB.
When memory is shared and then private, \Prenew{} leaves it open, and \Prenew{} is 1.18$\times$ to 1.68$\times$ slower than NB on two of the three machines. \Precheck{} rechecks this memory. In the two patterns of this kind, and when memory returns after 60\,s, it is equivalent to NB or faster on every machine. Neither policy is faster than NB in the patterns that change fastest. When memory changes node every second, or returns after 20\,s, \Precheck{} is
up to 1.39$\times$ slower than NB, and \Prenew{} is up to 1.42$\times$ slower. Carrefour's rules make their decisions every second. They are never slower than NB here, and faster than \Precheck{} in the patterns of the second and third kinds. Aggressive NB is also faster than \Precheck{} in the patterns of the second kind. Both cost the most in tail latency.

\begin{figure*}[t]
\centering
\includegraphics{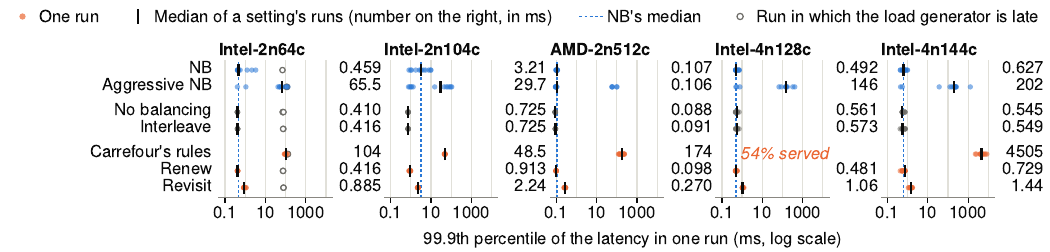}
\caption{The 99.9th percentile latency of memcached in each of the twelve runs of a setting, and their median. Gray rings: runs in which the load generator itself was more than 100\,ms behind its schedule (they count in the medians). On Intel-4n128c, the server does not sustain the load under Carrefour's rules, and the figure gives the share of requests that it serves.}
\label{fig:tail}
\end{figure*}

\paragraph{Tail latency.}
Run times do not show what a placement policy costs a latency-sensitive service. We therefore measure the 99.9th percentile latency of memcached~\cite{memcached} under an open-loop load (Figure~\ref{fig:tail}). The load ramps up for 60\,s to its target rate, 1.3 to 2.9 million requests per second depending on the machine. We then measure the latency for 240\,s at this rate. The load generator runs on CPUs that we reserve for it, and it measures the latency of each request from its scheduled send time. The memory of the server is first touched by the threads that use it, so a placement policy has little to repair.

The median 99.9th percentile of \Prenew{} is between 0.10 and 0.91\,ms, below that of NB on three machines, and equivalent to it on Intel-4n128c. On Intel-4n144c, it is 0.73\,ms against 0.63\,ms for NB, whose runs range from 0.44 to 0.99\,ms. \Precheck{} has a higher tail latency, because of its rechecks.  Its median is below that of NB on Intel-2n104c, and 1.9 to 2.5 times that of NB elsewhere.

Aggressive NB and Carrefour's rules have a far higher tail latency. Aggressive NB is erratic: on each machine, at least five of its twelve runs exceed 10\,ms, while its other runs stay at 1.4\,ms or less, so its median alone would hide this cost. Under Carrefour's rules, the 99.9th percentile exceeds 45\,ms in every run on the three two-node machines, and it exceeds 2.2\,s on Intel-4n144c. On Intel-4n128c, the server does not sustain the load: it serves 53\% to 56\% of the requests.

\Prenew{} thus suits latency-sensitive services, and programs in which shared memory stays shared. \Precheck{} also follows changes in the sharing of memory, at a higher tail latency. Carrefour's rules are never slower than NB when patterns change, at a much higher tail latency.

%% file: sections/08-discussion.tex
\section{Discussion}
\label{sec:discussion}

We discuss two limits of \sys, the number of keys and its scope. We then discuss the placement of threads.

\paragraph{Keys and number of NUMA nodes.}
The encoding of \S\ref{sec:mechanism} uses one key per set of NUMA nodes, so it takes 14 of the 15 keys that a process can allocate on a machine with four nodes, and it cannot support more nodes. A variant of our kernel uses one key per node instead. It supports up to 15 nodes, and it leaves eleven keys to the application on a machine with four nodes. In return, an observation window no longer reports every node that accesses a unit. We could not evaluate \sys on machines with more than four NUMA nodes: none of the several hundred machines of our testbed, Grid'5000, has both more than four nodes and protection keys. Our prototype runs on x86. Grid'5000 has no machine with the very recent Arm processors that have permission overlays (\S\ref{sec:background}).

\paragraph{Scope.}
\sys places the private anonymous memory of the processes that opt in (\S\ref{sec:impl}). For such a process, file-backed memory and memory shared with other processes stay in place. An application that uses protection keys itself can opt in. \sys then leaves it one key if the machine has four NUMA nodes, and at least nine keys if it has fewer nodes.

\paragraph{Thread placement.}
NB places threads as well as memory, whereas our policies only place memory. This sufficed in our experiments: with free threads, \Prenew{} and \Precheck{} are never slower than NB on average over our 16 programs (\S\ref{sec:eval-lines}). Thread placement is becoming extensible~\cite{sched-ext,syrup,enoki}, and we leave it to schedulers such as sched\_ext. In future work, a scheduler and a policy could exchange information: the policy could learn where a thread will move, and the scheduler could weigh the cost of migrating the thread's memory.

%% file: sections/09-related-work.tex
\section{Related Work}
\label{sec:related}

We compare key faults with the signals of earlier systems. We then discuss extensible policies and other uses of keys.

\paragraph{Scanning and hinting faults.}
NB~\cite{numa-balancing} and kMAF~\cite{kmaf} learn which NUMA node uses a page from faults that the kernel triggers on local and remote accesses. Since Linux 6.4, a thread scans only the mappings that it uses~\cite{numab-vma-scan}, and TPP~\cite{tpp} scans only slow tiers. These techniques scan less memory, whereas key faults occur only on remote accesses.

\paragraph{Samples and access frequency.}
Carrefour~\cite{carrefour}, Carrefour-LP~\cite{carrefour-lp}, and AsymSched~\cite{asymsched} place memory based on hardware samples, and an unmerged patch series of 2023 feeds NB with such samples~\cite{rao-ibs-numab}. Samples and DAMON~\cite{damon} reveal how often memory is accessed, which key faults do not. Key faults therefore cannot measure the memory traffic that Carrefour and BWAP~\cite{bwap} balance across nodes. They also cannot identify the pages that should stay in fast memory, as Thermostat~\cite{thermostat}, TPP, Nomad~\cite{nomad}, Memtis~\cite{memtis}, HeMem~\cite{hemem}, Colloid~\cite{colloid}, and others~\cite{arms,hybridtier,klocs,m5,memory-fit,tierce} do. In return, they report every first remote access to a unit.  Mitosis~\cite{mitosis}, vMitosis~\cite{vmitosis}, and numaPTE~\cite{numapte} replicate page tables, and node replication~\cite{node-replication,dyn-repl} and NrOS~\cite{nros} replicate individual data structures, not the data of unmodified programs.

\paragraph{Extensible kernel policies.}
Several systems make other memory management decisions extensible: eviction~\cite{cache-ext}, prefetching~\cite{fetchbpf}, paging~\cite{pageflex}, fault handling~\cite{bpf-fault-sosp}, the page size~\cite{ebpf-mm}, promotions between memory tiers~\cite{tierbpf}, or a whole memory manager~\cite{extmem,fbmm}. The closest work is a recent patch series in which an eBPF
program chooses, for each memory cgroup, whether NB runs and in which
mode~\cite{shao-bpf-numab,shao-bpf-numab-v4}. These systems expose decisions on existing kernel events, whereas \sys also adds a new event, the key fault.

\paragraph{Protection keys.}
Kard~\cite{kard} and ThreadShift~\cite{threadshift} monitor memory accesses with protection
keys: memory that is keyed for one thread faults when another thread accesses it, which
reveals a data race or a dependency between threads. In \sys, keys stand for sets of NUMA nodes, are
managed by the kernel, and serve to place memory. A VMware patent~\cite{vmware-locality} makes only remote accesses fault for a virtual machine: the hypervisor clears the present bit of remote pages in its shadow page tables. A present bit is the same for all the threads that share a page table, so it cannot make a page fault for one thread and not for another, as detecting remote accesses requires. With protection keys, this is possible because each thread has its own PKRU.

%% file: sections/10-conclusion.tex
\section{Conclusion}
\label{sec:conclusion}

NUMA balancing is slow to react because local and remote accesses fault alike, so the kernel must limit its scan rate. This paper presented \sys, an extensible NUMA balancer in which protection keys make only the first access from another NUMA node fault, and eBPF policies decide how to react. The policies that we wrote migrate misplaced memory, replicate read-mostly memory, or apply Carrefour's rules. On two four-node machines, \Prenew{} and \Precheck{} run 16 parallel programs 1.21$\times$ to 1.38$\times$ faster than NUMA balancing, whether threads stay in place or move.

\paragraph{Acknowledgments.} We thank Cl\'ement Gachod, whose Master's internship led to the idea of using memory protection keys for NUMA balancing. The internship was funded by Inria's D\'efi OS in 2024. Experiments presented in this paper were carried out using Grid'5000, one of the precursor infrastructures of the SLICES-FR testbed, operated by a scientific interest group including 14 major French academic institutes and Universities (see \url{https://slices-fr.eu/}).

\paragraph{AI use disclosure.} Anthropic (Claude) models were used to assist with coding and writing in the context of this work.

%% file: main.bbl
\begin{thebibliography}{10}

\bibitem{mitosis}
R.~Achermann, A.~Panwar, A.~Bhattacharjee, T.~Roscoe, and J.~Gandhi.
\newblock Mitosis: Transparently self-replicating page-tables for large-memory
  machines.
\newblock In {\em International Conference on Architectural Support for
  Programming Languages and Operating Systems (ASPLOS)}, 2020.

\bibitem{thermostat}
N.~Agarwal and T.~F. Wenisch.
\newblock Thermostat: Application-transparent page management for two-tiered
  main memory.
\newblock In {\em International Conference on Architectural Support for
  Programming Languages and Operating Systems (ASPLOS)}, 2017.

\bibitem{kard}
A.~Ahmad, S.~Lee, P.~Fonseca, and B.~Lee.
\newblock Kard: Lightweight data race detection with per-thread memory
  protection.
\newblock In {\em International Conference on Architectural Support for
  Programming Languages and Operating Systems (ASPLOS)}, 2021.

\bibitem{amit-tlb}
N.~Amit.
\newblock Optimizing the {TLB} shootdown algorithm with page access tracking.
\newblock In {\em USENIX Annual Technical Conference (USENIX ATC)}, 2017.

\bibitem{amit-shootdowns}
N.~Amit, A.~Tai, and M.~Wei.
\newblock Don't shoot down {TLB} shootdowns!
\newblock In {\em European Conference on Computer Systems (EuroSys)}, 2020.

\bibitem{arm-features}
{Arm Limited}.
\newblock Feature names in {A-profile} architecture.
\newblock Arm document 109697\_2025\_03\_en, 2025.

\bibitem{npb}
D.~H. Bailey, E.~Barszcz, J.~T. Barton, D.~S. Browning, R.~L. Carter, L.~Dagum,
  R.~A. Fatoohi, P.~O. Frederickson, T.~A. Lasinski, R.~S. Schreiber, H.~D.
  Simon, V.~Venkatakrishnan, and S.~K. Weeratunga.
\newblock The {NAS} parallel benchmarks.
\newblock {\em The International Journal of Supercomputing Applications}, 5(3),
  1991.

\bibitem{annoy}
E.~Bernhardsson.
\newblock {Annoy}: Approximate nearest neighbors oh yeah.
\newblock Spotify, \url{https://github.com/spotify/annoy}, 2023.
\newblock Version 1.17.3.

\bibitem{nros}
A.~Bhardwaj, C.~Kulkarni, R.~Achermann, I.~Calciu, S.~Kashyap, R.~Stutsman,
  A.~Tai, and G.~Zellweger.
\newblock {NrOS}: Effective replication and sharing in an operating system.
\newblock In {\em Symposium on Operating Systems Design and Implementation
  (OSDI)}, 2021.

\bibitem{node-replication}
I.~Calciu, S.~Sen, M.~Balakrishnan, and M.~K. Aguilera.
\newblock Black-box concurrent data structures for {NUMA} architectures.
\newblock In {\em International Conference on Architectural Support for
  Programming Languages and Operating Systems (ASPLOS)}, 2017.

\bibitem{fetchbpf}
X.~Cao, S.~Patel, S.~Y. Lim, X.~Han, and T.~Pasquier.
\newblock {FetchBPF}: Customizable prefetching policies in {Linux} with {eBPF}.
\newblock In {\em USENIX Annual Technical Conference (USENIX ATC)}, 2024.

\bibitem{carrefour}
M.~Dashti, A.~Fedorova, J.~Funston, F.~Gaud, R.~Lachaize, B.~Lepers,
  V.~Qu{\'e}ma, and M.~Roth.
\newblock Traffic management: A holistic approach to memory placement on {NUMA}
  systems.
\newblock In {\em International Conference on Architectural Support for
  Programming Languages and Operating Systems (ASPLOS)}, 2013.

\bibitem{memory-fit}
C.~Deng, H.~S. Shim, E.~Laufer, A.~Eaton, D.~Tennenhouse, T.~Weissman, and
  P.~Levis.
\newblock Memory fit: Architectural support for page placement by learning
  models of good behavior.
\newblock arXiv preprint 2611.07506, 2026.

\bibitem{kmaf}
M.~Diener, E.~H.~M. Cruz, P.~O.~A. Navaux, A.~Busse, and H.-U. Hei{\ss}.
\newblock {kMAF}: Automatic kernel-level management of thread and data
  affinity.
\newblock In {\em International Conference on Parallel Architectures and
  Compilation Techniques (PACT)}, 2014.

\bibitem{faiss}
M.~Douze, A.~Guzhva, C.~Deng, J.~Johnson, G.~Szilvasy, P.-E. Mazar{\'e},
  M.~Lomeli, L.~Hosseini, and H.~J{\'e}gou.
\newblock The {Faiss} library.
\newblock {\em IEEE Transactions on Big Data}, 12(2), 2026.

\bibitem{memcached}
B.~Fitzpatrick.
\newblock Distributed caching with {Memcached}.
\newblock {\em Linux Journal}, 2004(124):5, Aug. 2004.

\bibitem{funston-containers}
J.~Funston, M.~Lorrillere, A.~Fedorova, B.~Lepers, D.~Vengerov, J.-P. Lozi, and
  V.~Qu{\'e}ma.
\newblock Placement of virtual containers on {NUMA} systems: A practical and
  comprehensive model.
\newblock In {\em USENIX Annual Technical Conference (USENIX ATC)}, 2018.

\bibitem{numapte}
B.~Gao, Q.~Kang, H.-W. Tee, K.~T.~N. Chu, A.~Sanaee, and D.~Jevdjic.
\newblock {numaPTE}: Managing page-tables and {TLBs} on {NUMA} systems.
\newblock arXiv preprint 2401.15558, 2024.

\bibitem{carrefour-lp}
F.~Gaud, B.~Lepers, J.~Decouchant, J.~Funston, A.~Fedorova, and V.~Qu{\'e}ma.
\newblock Large pages may be harmful on {NUMA} systems.
\newblock In {\em USENIX Annual Technical Conference (USENIX ATC)}, 2014.

\bibitem{numa-balancing}
M.~Gorman.
\newblock {[PATCH 00/49] Automatic NUMA Balancing v10}.
\newblock Linux kernel mailing list, Dec. 2012.

\bibitem{epk}
J.~Gu, H.~Li, W.~Li, Y.~Xia, and H.~Chen.
\newblock {EPK}: Scalable and efficient memory protection keys.
\newblock In {\em USENIX Annual Technical Conference (USENIX ATC)}, 2022.

\bibitem{bwap}
D.~Gureya, J.~Neto, R.~Karimi, J.~Barreto, P.~Bhatotia, V.~Qu{\'e}ma,
  R.~Rodrigues, P.~Romano, and V.~Vlassov.
\newblock Bandwidth-aware page placement in {NUMA}.
\newblock In {\em International Parallel and Distributed Processing Symposium
  (IPDPS)}, 2020.

\bibitem{resnet}
K.~He, X.~Zhang, S.~Ren, and J.~Sun.
\newblock Deep residual learning for image recognition.
\newblock In {\em Conference on Computer Vision and Pattern Recognition
  (CVPR)}, 2016.

\bibitem{hodor}
M.~Hedayati, S.~Gravani, E.~Johnson, J.~Criswell, M.~L. Scott, K.~Shen, and
  M.~Marty.
\newblock Hodor: Intra-process isolation for high-throughput data plane
  libraries.
\newblock In {\em USENIX Annual Technical Conference (USENIX ATC)}, 2019.

\bibitem{minife}
M.~A. Heroux, D.~W. Doerfler, P.~S. Crozier, J.~M. Willenbring, H.~C. Edwards,
  A.~Williams, M.~Rajan, E.~R. Keiter, H.~K. Thornquist, and R.~W. Numrich.
\newblock Improving performance via mini-applications.
\newblock Technical Report SAND2009-5574, Sandia National Laboratories, 2009.

\bibitem{dyn-repl}
E.~Hunhoff, Z.~McKevitt, A.~Bhardwaj, R.~Achermann, G.~Zellweger, M.~K.
  Aguilera, and E.~Keller.
\newblock Dynamic {NUMA}-aware data structure replication.
\newblock In {\em International Parallel and Distributed Processing Symposium
  (IPDPS)}, 2026.

\bibitem{extmem}
S.~Jalalian, S.~Patel, M.~Rezaei~Hajidehi, M.~Seltzer, and A.~Fedorova.
\newblock {ExtMem}: Enabling application-aware virtual memory management for
  data-intensive applications.
\newblock In {\em USENIX Annual Technical Conference (USENIX ATC)}, 2024.

\bibitem{syrup}
K.~Kaffes, J.~T. Humphries, D.~Mazi{\`e}res, and C.~Kozyrakis.
\newblock Syrup: User-defined scheduling across the stack.
\newblock In {\em Symposium on Operating Systems Principles (SOSP)}, 2021.

\bibitem{klocs}
S.~Kannan, Y.~Ren, and A.~Bhattacharjee.
\newblock {KLOCs}: Kernel-level object contexts for heterogeneous memory
  systems.
\newblock In {\em International Conference on Architectural Support for
  Programming Languages and Operating Systems (ASPLOS)}, 2021.

\bibitem{kripke}
A.~J. Kunen, T.~S. Bailey, and P.~N. Brown.
\newblock {KRIPKE}: A massively parallel transport mini-app.
\newblock In {\em Joint International Conference on Mathematics and
  Computation, Supercomputing in Nuclear Applications and the Monte Carlo
  Method (M\&C)}, 2015.

\bibitem{memtis}
T.~Lee, S.~K. Monga, C.~Min, and Y.~I. Eom.
\newblock {MEMTIS}: Efficient memory tiering with dynamic page classification
  and page size determination.
\newblock In {\em Symposium on Operating Systems Principles (SOSP)}, 2023.

\bibitem{flexos}
H.~Lefeuvre, V.-A. B{\u{a}}doiu, A.~Jung, S.~L. Teodorescu, S.~Rauch, F.~Huici,
  C.~Raiciu, and P.~Olivier.
\newblock {FlexOS}: Towards flexible {OS} isolation.
\newblock In {\em International Conference on Architectural Support for
  Programming Languages and Operating Systems (ASPLOS)}, 2022.

\bibitem{asymsched}
B.~Lepers, V.~Qu{\'e}ma, and A.~Fedorova.
\newblock Thread and memory placement on {NUMA} systems: Asymmetry matters.
\newblock In {\em USENIX Annual Technical Conference (USENIX ATC)}, 2015.

\bibitem{hnswlib}
Y.~A. Malkov and D.~A. Yashunin.
\newblock Efficient and robust approximate nearest neighbor search using
  hierarchical navigable small world graphs.
\newblock {\em IEEE Transactions on Pattern Analysis and Machine Intelligence},
  42(4), 2020.

\bibitem{cloverleaf}
A.~C. Mallinson, D.~A. Beckingsale, W.~P. Gaudin, J.~A. Herdman, J.~M.
  Levesque, and S.~A. Jarvis.
\newblock {CloverLeaf}: Preparing hydrodynamics codes for exascale.
\newblock In {\em Cray User Group Conference (CUG)}, 2013.

\bibitem{tpp}
H.~A. Maruf, H.~Wang, A.~Dhanotia, J.~Weiner, N.~Agarwal, P.~Bhattacharya,
  C.~Petersen, M.~Chowdhury, S.~Kanaujia, and P.~Chauhan.
\newblock {TPP}: Transparent page placement for {CXL}-enabled tiered-memory.
\newblock In {\em International Conference on Architectural Support for
  Programming Languages and Operating Systems (ASPLOS)}, 2023.

\bibitem{enoki}
S.~Miller, A.~Kumar, T.~Vakharia, A.~Chen, D.~Zhuo, and T.~Anderson.
\newblock Enoki: High velocity {Linux} kernel scheduler development.
\newblock In {\em European Conference on Computer Systems (EuroSys)}, 2024.

\bibitem{ebpf-mm}
K.~Mores, S.~Psomadakis, and G.~Goumas.
\newblock {eBPF-mm}: Userspace-guided memory management in {Linux} with {eBPF}.
\newblock arXiv preprint 2409.11220, 2024.

\bibitem{threadshift}
A.~Murat, C.~Burgelin, and R.~Guerraoui.
\newblock {ThreadShift}: Transparent thread-level offloading on transient cloud
  resources using {MPKs}.
\newblock arXiv preprint 2609.32153, 2026.

\bibitem{colorguard}
S.~Narayan, T.~Garfinkel, E.~Johnson, Z.~Yedidia, Y.~Wang, A.~Brown,
  A.~Vahldiek-Oberwagner, M.~LeMay, W.~Huang, X.~Wang, M.~Sun, D.~Tullsen, and
  D.~Stefan.
\newblock Segue \& {ColorGuard}: Optimizing {SFI} performance and scalability
  on modern architectures.
\newblock In {\em International Conference on Architectural Support for
  Programming Languages and Operating Systems (ASPLOS)}, 2025.

\bibitem{vmware-locality}
V.~Pandey, O.~Agesen, A.~Garthwaite, C.~Waldspurger, and R.~Venkatasubramanian.
\newblock System and method for improving memory locality of virtual machines.
\newblock US Patent 8,037,280 B2, assigned to VMware, 2011.

\bibitem{vmitosis}
A.~Panwar, R.~Achermann, A.~Basu, A.~Bhattacharjee, K.~Gopinath, and J.~Gandhi.
\newblock Fast local page-tables for virtualized {NUMA} servers with
  {vMitosis}.
\newblock In {\em International Conference on Architectural Support for
  Programming Languages and Operating Systems (ASPLOS)}, 2021.

\bibitem{libmpk}
S.~Park, S.~Lee, W.~Xu, H.~Moon, and T.~Kim.
\newblock libmpk: Software abstraction for {Intel} memory protection keys
  ({Intel MPK}).
\newblock In {\em USENIX Annual Technical Conference (USENIX ATC)}, 2019.

\bibitem{numab-vma-scan}
K.~T. Raghavendra.
\newblock sched/numa: enhance vma scanning logic.
\newblock Linux kernel commit fc137c0ddab2, Apr. 2023.

\bibitem{rao-ibs-numab}
B.~B. Rao.
\newblock {[RFC PATCH 0/5] Memory access profiler(IBS) driven NUMA balancing}.
\newblock Linux kernel mailing list, Feb. 2023.

\bibitem{hemem}
A.~Raybuck, T.~Stamler, W.~Zhang, M.~Erez, and S.~Peter.
\newblock {HeMem}: Scalable tiered memory management for big data applications
  and real {NVM}.
\newblock In {\em Symposium on Operating Systems Principles (SOSP)}, 2021.

\bibitem{cubicleos}
V.~A. Sartakov, L.~Vilanova, and P.~Pietzuch.
\newblock {CubicleOS}: A library {OS} with software componentisation for
  practical isolation.
\newblock In {\em International Conference on Architectural Support for
  Programming Languages and Operating Systems (ASPLOS)}, 2021.

\bibitem{shao-bpf-numab}
Y.~Shao.
\newblock {[RFC PATCH bpf-next 0/3] BPF-based NUMA balancing}.
\newblock Mailing lists bpf and linux-mm, Jan. 2026.

\bibitem{shao-bpf-numab-v4}
Y.~Shao.
\newblock {[RFC PATCH bpf-next v4 0/4] BPF-based per-cgroup NUMA balancing mode
  selection}.
\newblock Linux kernel mailing list, Nov. 2026.

\bibitem{hybridtier}
K.~Song, J.~Yang, Z.~Wang, J.~Zhao, S.~Liu, and G.~Pekhimenko.
\newblock {HybridTier}: An adaptive and lightweight {CXL}-memory tiering
  system.
\newblock In {\em International Conference on Architectural Support for
  Programming Languages and Operating Systems (ASPLOS)}, 2025.

\bibitem{m5}
Y.~Sun, J.~Kim, Z.~Yu, J.~Zhang, S.~Chai, M.~J. Kim, H.~Nam, J.~Park, E.~Na,
  Y.~Yuan, R.~Wang, J.~H. Ahn, T.~Xu, and N.~S. Kim.
\newblock {M5}: Mastering page migration and memory management for {CXL}-based
  tiered memory systems.
\newblock In {\em International Conference on Architectural Support for
  Programming Languages and Operating Systems (ASPLOS)}, 2025.

\bibitem{fbmm}
B.~Tabatabai, J.~Sorenson, and M.~M. Swift.
\newblock {FBMM}: Making memory management extensible with filesystems.
\newblock In {\em USENIX Annual Technical Conference (USENIX ATC)}, 2024.

\bibitem{sched-ext}
{The Linux kernel developers}.
\newblock Extensible scheduler class.
\newblock Linux kernel documentation,
  \path{Documentation/scheduler/sched-ext.rst}, 2024.
\newblock Linux 6.12.

\bibitem{damon}
{The Linux kernel developers}.
\newblock {DAMON}: {Data Access MONitoring} and access-aware system operations.
\newblock Linux kernel documentation,
  \path{Documentation/admin-guide/mm/damon/index.rst}, 2026.
\newblock Linux 7.2.8.

\bibitem{linux-pkeys}
{The Linux kernel developers}.
\newblock Memory protection keys.
\newblock Linux kernel documentation,
  \path{Documentation/core-api/protection-keys.rst}, 2026.
\newblock Linux 7.2.8.

\bibitem{lammps}
A.~P. Thompson, H.~M. Aktulga, R.~Berger, D.~S. Bolintineanu, W.~M. Brown,
  P.~S. Crozier, P.~J. {in 't Veld}, A.~Kohlmeyer, S.~G. Moore, T.~D. Nguyen,
  R.~Shan, M.~J. Stevens, J.~Tranchida, C.~Trott, and S.~J. Plimpton.
\newblock {LAMMPS}: A flexible simulation tool for particle-based materials
  modeling at the atomic, meso, and continuum scales.
\newblock {\em Computer Physics Communications}, 271, 2022.

\bibitem{xsbench}
J.~R. Tramm, A.~R. Siegel, T.~Islam, and M.~Schulz.
\newblock {XSBench}: The development and verification of a performance
  abstraction for {Monte Carlo} reactor analysis.
\newblock In {\em Reactor Physics Topical Meeting (PHYSOR)}, 2014.

\bibitem{onednn}
{UXL Foundation}.
\newblock {oneAPI Deep Neural Network Library (oneDNN)}.
\newblock \url{https://github.com/uxlfoundation/oneDNN}, 2026.
\newblock Development versions 3.15 and 3.16 (main branch, November and
  December 2026).

\bibitem{erim}
A.~Vahldiek-Oberwagner, E.~Elnikety, N.~O. Duarte, M.~Sammler, P.~Druschel, and
  D.~Garg.
\newblock {ERIM}: Secure, efficient in-process isolation with protection keys
  ({MPK}).
\newblock In {\em USENIX Security Symposium (USENIX Security)}, 2019.

\bibitem{colloid}
M.~Vuppalapati and R.~Agarwal.
\newblock Tiered memory management: Access latency is the key!
\newblock In {\em Symposium on Operating Systems Principles (SOSP)}, 2024.

\bibitem{tierbpf}
X.~Wang, T.~Zussman, B.~Ma, A.~Cidon, and D.~Li.
\newblock {TierBPF}: Page migration admission control for tiered memory via
  {eBPF}.
\newblock arXiv preprint 2604.12300, 2026.

\bibitem{nomad}
L.~Xiang, Z.~Lin, W.~Deng, H.~Lu, J.~Rao, Y.~Yuan, and R.~Wang.
\newblock Nomad: Non-exclusive memory tiering via transactional page migration.
\newblock In {\em Symposium on Operating Systems Design and Implementation
  (OSDI)}, 2024.

\bibitem{tierce}
H.~Xu, B.~Inceisci, H.~Li, Z.~Zhang, and H.~Li.
\newblock Tierce: Observability-driven tiered memory management for colocated
  workloads.
\newblock In {\em Symposium on Operating Systems Principles (SOSP)}, 2026.

\bibitem{arms}
S.~Yadalam, K.~Kanellis, M.~Swift, and S.~Venkataraman.
\newblock {ARMS}: Adaptive and robust memory tiering system.
\newblock arXiv preprint 2508.04417, 2025.

\bibitem{pageflex}
A.~Yelam, K.~Wu, Z.~Guo, S.~Yang, R.~Shashidhara, W.~Xu, S.~Novakovi{\'c},
  A.~C. Snoeren, and K.~Keeton.
\newblock {PageFlex}: Flexible and efficient user-space delegation of {Linux}
  paging policies with {eBPF}.
\newblock In {\em USENIX Annual Technical Conference (USENIX ATC)}, 2025.

\bibitem{sched-debugfs}
P.~Zijlstra.
\newblock sched: Move {SCHED\_DEBUG} sysctl to debugfs.
\newblock Linux kernel commit 8a99b6833c88, Apr. 2021.

\bibitem{bpf-fault-sosp}
T.~Zussman, R.~Dey, H.~Zengin, Y.~Fang, D.~Hildenbrand, and A.~Cidon.
\newblock It's the kernel's fault! {C}ustom page fault handling with
  bpf\_fault.
\newblock In {\em Symposium on Operating Systems Principles (SOSP)}, 2026.

\bibitem{cache-ext}
T.~Zussman, I.~Zarkadas, J.~Carin, A.~Cheng, H.~Franke, J.~Pfefferle, and
  A.~Cidon.
\newblock cache\_ext: Customizing the page cache with {eBPF}.
\newblock In {\em Symposium on Operating Systems Principles (SOSP)}, 2025.

\end{thebibliography}
